\documentclass[12pt]{amsart}
\usepackage{amssymb}
\usepackage{amsfonts}
\usepackage{amssymb,latexsym}
\usepackage{enumerate}
\usepackage{mathrsfs}
\usepackage{url}
\usepackage{rotating}
\usepackage{lscape}
\usepackage{hyperref}
\allowdisplaybreaks

\makeatletter
\@namedef{subjclassname@2020}{%
	\textup{2020} Mathematics Subject Classification}
\makeatother

\hypersetup{
  colorlinks=true,
  linkcolor=blue,
  citecolor=blue,
  urlcolor=blue
}

\newcommand{\Q}{\mathbb{Q}}
\newcommand{\Z}{\mathbb{Z}}
\newcommand{\N}{\mathbb{N}}
\newcommand{\R}{\mathbb{R}}
\newcommand{\C}{\mathbb{C}}
\newcommand{\Qp}{\mathbb{Q}_p}
\newcommand{\Zp}{\mathbb{Z}_p}
\newcommand{\Cp}{\mathbb{C}_p}
\newcommand{\OO}{\mathcal{O}}
\newcommand{\K}{\mathcal{K}}
\newcommand{\T}{\mathcal{T}}
\newcommand{\Ep}{E_p}
\newcommand{\rp}{r_p}
\newcommand{\muf}{\mu_{-1}}
\newcommand{\free}{\mathrm{free}}
\newcommand{\Vol}{\mathrm{Vol}}
\newcommand{\dd}{\mathrm{d}}
\newcommand{\sinp}{\sin_p}
\newcommand{\cosp}{\cos_p}
\newcommand{\logp}{\log_p}
\newcommand{\abs}[1]{\lvert #1\rvert_p}
\newcommand{\norm}[1]{\lVert #1\rVert}

\newtheorem{theorem}{Theorem}[section]
\newtheorem{lemma}[theorem]{Lemma}
\newtheorem{proposition}[theorem]{Proposition}
\newtheorem{corollary}[theorem]{Corollary}

\theoremstyle{definition}
\newtheorem{remark}[theorem]{Remark}
\newtheorem{definition}[theorem]{Definition}
\newtheorem{example}[theorem]{Example}

\usepackage{array}
\numberwithin{equation}{section} 

\begin{document}

\title[Quantum fluctuations in $p$-adic valued path integrals]{Quantum
fluctuations in $p$-adic valued path integrals}

\author{Su Hu}
\address{Department of Mathematics, South China University of Technology,
Guangzhou, Guangdong 510640, China}
\email{mahusu@scut.edu.cn}

\author{Min-Soo Kim}
\address{Department of Mathematics Education, Kyungnam University,
Changwon, Gyeongnam 51767, Republic of Korea}
\email{mskim@kyungnam.ac.kr}


\begin{abstract}
We extend the finite-partition path integral for $\mathbb{C}_p$-valued
wave functions beyond tree level by incorporating fluctuations around
the classical path. The atomic measures at the conditional stationary
points are replaced by bounded $\mathbb{C}_p$-valued measures of total
mass and norm one, called fluctuation kernels, centred at the same
points and with widths determined by the Gel'fand--Yaglom recursion.
Fluctuation kernels form an abelian group under convolution and satisfy
$\nu^{*p^M}\to\delta_0$ weakly: refinement is therefore governed by a
law of large numbers rather than a central limit theorem. The $p$-adic
Gel'fand--Yaglom recursion has no caustics in its domain. Within the
Bernoulli family, reflection symmetry singles out the fermionic measure
$\mu_{-1}$, the convolution inverse of a fair coin. For this kernel, the
amplitude of every quadratic action of Mehler type, including the free
particle and the harmonic oscillator, equals the character of the
classical action at every finite partition and for every admissible
fluctuation width, although the normalized path deviations retain
nontrivial binomial limit laws. In nodal coordinates, fermionic
fluctuations instead generate a position-independent prefactor. A
polymer expansion shows that, up to an error bounded by $|\beta|_p^K$
in the coupling $\beta$, this prefactor is a $p$-adic analytic function
of the number $K$ of time slices. For analytic potentials supported on
$\mathbb{Z}_p$, the continuum amplitude between distinct endpoints, for
an arbitrary kernel $\nu$, is the tree-level perfect amplitude of a
renormalized potential $V_\nu$. The map $V\mapsto V_\nu$ is an
isometric bijection, and the kernels act on potentials through their
convolution group. Fluctuations thus induce a reversible
renormalization-group action, with different kernels corresponding to
different renormalization schemes. For $\mu_{-1}$, the bare Boltzmann
weight is recovered as the two-point average of the renormalized one.
\end{abstract}
\maketitle

\section{Introduction}
Throughout this paper, we use the following notation:
$$
\begin{aligned}
\mathbb{N}\;&:\ \text{the set of positive integers},\\
\mathbb{C}\;&:\ \text{the field of complex numbers},\\
p\;&:\ \text{an odd rational prime},\\
\mathbb{Z}_p\;&:\ \text{the ring of $p$-adic integers},\\
\mathbb{Q}_p\;&:\ \text{the field of fractions of $\mathbb{Z}_p$},\\
\mathbb{C}_p\;&:\ \text{the completion of a fixed algebraic closure of $\mathbb{Q}_p$}.
\end{aligned}
$$
We also write $\mathbb{N}_0=\mathbb{N}\cup\{0\}$.

\subsection{Fluctuations around the classical path}

In Feynman's formulation of quantum mechanics the propagator is a sum over
paths weighted by $e^{iS/\hbar}$ \cite{FeynmanHibbs,Schulman,Kleinert}. Its
semiclassical form is the Van Vleck--Morette formula
\cite{VanVleck,Morette}
\begin{equation}\label{eq:VVM}
U(y,T;x,0)=\frac{1}{\sqrt{2\pi i\hbar}}\,
\Big\lvert\frac{\partial^2 S_{\mathrm{cl}}}{\partial x\,\partial y}\Big\rvert^{1/2}
\exp\Big(\frac{i}{\hbar}S_{\mathrm{cl}}(x,y;T)-\frac{i\pi}{2}\mu\Big).
\end{equation}
The exponential is the stationary-phase, or tree-level, contribution of the
classical path. The prefactor is the contribution of the quantum fluctuations
around it, and the Maslov index $\mu$ counts the caustics met along the path
\cite{MaslovFedoriuk,Gutzwiller}. For quadratic Lagrangians \eqref{eq:VVM} is
exact. In the time-sliced theory the fluctuation integral is diagonalized by
the Gel'fand--Yaglom recursion \cite{GY}: the intermediate positions
$x_1,\dots,x_{K-1}$ are integrated successively, the $r$-th integral is a
Gaussian centred at the conditional stationary point $d_r$ of the first $r+1$
slices, and it contributes the pivot $s_{r+1}/s_r$, where
$s_{r+1}=2\cos\theta\,s_r-s_{r-1}$. The product of the pivots is
$\prod_{r=1}^{K-1}s_{r+1}/s_r=s_K/s_1=s_K=\sin(K\theta)/\sin\theta$ (as
$s_1=1$), the discrete Van Vleck determinant, and its
zeros are the caustics.

\subsection{Path integrals over $\Qp$}

Volovich proposed that at very small scales the geometry of space-time may be
non-Archimedean \cite{Volovich87,Volovich}, and Vladimirov and Volovich
initiated quantum mechanics over the field $\Qp$ of $p$-adic numbers
\cite{VV}; see \cite{VVZ,BF,DKKV} for surveys. Two frameworks have developed.

In the first, wave functions are complex valued, $\psi\colon\Qp\to\C$. Haar
measure, the additive character $\chi_p(x)=e^{2\pi i\{x\}_p}$ and $L^2$
spectral theory are available. Zelenov gave a rigorous meaning to the
$p$-adic path integral \cite{Zelenov}, and Djordjevi\'c and Dragovich computed
it for quadratic actions \cite{DD}; the result has the form \eqref{eq:VVM},
with a prefactor given by the number-theoretic function $\lambda_p$ and a
power of the $p$-adic norm of $\partial^2S_{\mathrm{cl}}/\partial x\partial y$.
The same framework underlies $p$-adic string amplitudes \cite{FO,FW},
hierarchical models and their renormalization group
\cite{Dyson,BS,LM,Meurice,ACG}, $p$-adic AdS/CFT \cite{Gubser}, and recent
work on $p$-adic quantum states \cite{AMP}.

In the second framework, initiated by Khrennikov
\cite{Khr90,Khr91,Khr94,Khr97,AlbKhr}, the wave functions themselves take
values in a non-Archimedean field, $\psi\colon\Qp\to\Cp$ or $\Cp\to\Cp$. Here
probabilities are $p$-adic numbers interpreted through the stabilization of
relative frequencies \cite{Khr94}, Gaussian distributions are analytic
functionals defined by their Laplace transform \cite{Khr95,AlbKhr}, and
spectral theory takes a different form \cite{Vishik,Kochubei,HKspec}. The
present paper belongs to this second framework.

\subsection{The stationary-phase theory}

In \cite{HK1} we constructed a finite-partition propagator for $\Cp$-valued
wave functions. A $p$-adic time segment is divided into $K=p^{N-n}$
subsegments by Zelenov's partition, the action is summed over the slices, and
the intermediate positions are integrated successively against Dirac measures
$\delta_{d_r}$ whose centres $d_r$ are exactly the conditional stationary
points of the Gel'fand--Yaglom recursion. For the free particle the result is
\begin{equation}\label{eq:introfree}
U_{\free}(y,x)=e_p\Big(\frac{a\,m\,(y-x)^2}{2p^N}\Big),
\end{equation}
independently of the partition level, where $e_p$ is the $p$-adic exponential
and $a\in\Cp$ plays the role of $1/\hbar$. In \cite{HK2} we showed that this
construction is an exact block decimation of lattice actions at tree level,
in the sense of the perfect actions of Hasenfratz and Niedermayer \cite{HN}:
under refinement a potential supported on $\Zp$ flows to a scale-covariant
action $W^*[V]$, and under coarsening the harmonic oscillator flows to a free
particle with renormalized mass. These two papers give the first factor of
\eqref{eq:VVM}, the character of the classical action, together with its
renormalization theory.

\subsection{The fluctuation problem}

The subject of this paper is the second factor of \eqref{eq:VVM}: what does
the integral over fluctuations around the classical path become when the
amplitudes are $p$-adic numbers?

Two structural facts determine the form of the answer. First, there is no
non-zero bounded translation-invariant $\Cp$-valued measure on $\Qp$
(Proposition~\ref{prop:nohaar}). Second, the quadratic character
$\eta\mapsto e_p(\Lambda\eta^2/2)$ is defined exactly when
$\abs{\Lambda}<\rp:=p^{-1/(p-1)}$, while the Gaussian moments attached to it
are bounded exactly when $\abs{\Lambda}>\rp$
(Proposition~\ref{prop:complement}); this reflects the unboundedness of the
$p$-adic Gaussian distribution discovered by Endo and Khrennikov \cite{EK}.
Hence the law of the fluctuations is not produced by the kinetic term of the
action, as it is over $\R$. It is an independent datum of the theory, in the
same way as the atomic measures are a datum of \cite{HK1}. The natural class
of data consists of the bounded $\Cp$-valued measures $\nu$ on $\Zp$ of total
mass one and norm one, which we call \emph{fluctuation kernels}
(Definition~\ref{def:adm}).

The construction is then dictated by \cite{HK1}. The $r$-th Dirac measure
$\delta_{d_r}$ is replaced by the image of $\nu$ under
$\eta\mapsto d_r+w_r\eta$: the centre is the same conditional stationary
point, and the kernel describes the displacement from it
(Definition~\ref{def:prop}). With $\nu=\delta_0$, or with all widths
$w_r=0$, one recovers \cite[Eq.~(13)]{HK1}. The widths are taken proportional
to the Gel'fand--Yaglom solution, $w_r=s_r\sigma$; this is the scaling for
which the rescaled deviations from the classical path have stationary
independent increments and for which the fluctuation action remains in the
domain of the character uniformly in the partition
(Remark~\ref{rem:width}).

\subsection{Why the fermionic measure}

Among the fluctuation kernels one plays a distinguished role: the
\emph{fermionic $p$-adic measure} $\muf$, defined by
\begin{equation}\label{eq:introfermi}
\int_{\Zp}f(\eta)\,\dd\muf(\eta)=\lim_{L\to\infty}\sum_{k=0}^{p^L-1}(-1)^kf(k).
\end{equation}
It was found independently by Katz \cite{Katz}, Osipov~\cite{Osipov}, 
Shiratani and Yamamoto
\cite{SY} and T.~Kim \cite{TKim02,TKim07}, and it underlies the $p$-adic
Euler zeta functions \cite{KH12}. Four properties explain its role here.

\emph{It is the bounded substitute for Haar measure.} Let $\tau$ denote the
unit shift. Translation invariance is the equation $(\tau-1)\nu=0$, which has
no non-zero bounded solution. Allowing a source leads to the Volkenborn
integral \cite{Volkenborn,Schikhof}, whose generating function $t/(e^t-1)$ is
the Bose--Planck factor and which is not a bounded measure. The obstruction is
a zero mode: $\tau-1$ annihilates the constants. Twisting the shift by a sign
removes the zero mode, and the equation $(\tau+1)\nu=2\delta_0$ has the unique
solution $\nu=\muf$, of norm one, because $2$ is a $p$-adic unit for odd $p$.
Its generating function is the Fermi--Dirac factor $2/(e^t+1)$. This is the
familiar distinction between periodic and antiperiodic boundary conditions in
bosonic and fermionic determinants, and it is the precise sense of the word
``fermionic''.

\emph{It is the inverse of a fair coin.} The equation $(\tau+1)\muf=2\delta_0$
says that $\muf$ is the convolution inverse of
$\frac12(\delta_0+\delta_1)$, the law of one fair binary digit and the
elementary step of a symmetric random walk. Fluctuation kernels form a group
under convolution (Lemma~\ref{lem:group}), so that in the $\Cp$-valued theory
the inverse of a diffusion step is as legitimate a kernel as the step itself.

\emph{It is isotropic.} In the family $\nu_c$ of convolution inverses of the
Bernoulli laws $(1-c)\delta_0+c\,\delta_1$, the measure $\muf=\nu_{1/2}$ is the
only non-atomic member that is invariant under a reflection
(Proposition~\ref{prop:select}). It has two reflection principles: every even
function is integrated by evaluation at the origin, and $\muf$ is symmetric
about its mean $-\frac12$.

\emph{It is the $p$-adic completion of the caustic lattice.} Over $\R$ the Van
Vleck determinant of the harmonic oscillator is the alternating sum
$\sum_k(-1)^k m/(T-kT_c)$ of free determinants over the lattice of caustic
times, the signs being the squares of the Maslov phases
(Section~\ref{sec:lattice}). The right-hand side of \eqref{eq:introfermi} is
the same alternating lattice, which converges $p$-adically without any
regularization.

\subsection{Main results}
\smallskip
%% REV: (R1) last sentence.
\noindent\textbf{(R1) Structure of fluctuation kernels}
(Section~\ref{sec:kernels}). The kernels form a group $\K$ isomorphic to
$1+T\OO[[T]]$ and carrying convolution powers $\nu^{*\alpha}$ for
$\alpha\in\Zp$. They satisfy a law of large numbers: $\nu^{*p^M}\to\delta_0$
weakly, with an explicit rate (Theorem~\ref{thm:lln}). Consequently
$\delta_0$ is the only kernel with convolution roots of every order $p^n$
(Corollary~\ref{cor:div}), which characterizes the atomic kernel of
\cite{HK1} intrinsically as the only kernel that is compatible with all
partition levels.

\smallskip
%% REV: (R2). The refinement limit for arbitrary kernels is stated for the
%% free particle; the absence of caustics is stated for every kernel; the two
%% regimes of the law of the path are distinguished.
\noindent\textbf{(R2) Exactness of the classical amplitude}
(Section~\ref{sec:quad}). The Gel'fand--Yaglom solution satisfies
$\abs{s_r}=\abs r$, so that the recursion has no caustic, for every kernel
(Proposition~\ref{prop:caustic}). For a quadratic slice action with lattice
angle $\theta$ and an arbitrary kernel, the amplitude in conditional
coordinates factorizes as
$$
\begin{aligned}
U^{(K)}_{\nu,\sigma}(y,x)&=e_p\big(a\,S^{(K)}(x,y)\big)
\prod_{r=1}^{K-1}\Phi_\nu\Big(\frac{a\kappa\sigma^2}{2}\,s_rs_{r+1}\Big),\\
\Phi_\nu(t)&=\int_{\Zp}e_p(t\eta^2)\,\dd\nu(\eta),
\end{aligned}
$$
where $S^{(K)}$ is the classical action (Theorem~\ref{thm:select}). The
product is identically $1$ if and only if the even part of $\nu$ is
$\delta_0$; in the Bernoulli family this singles out $\muf$. For $\muf$ the
amplitude of the free particle and of the harmonic oscillator is therefore the
classical one for every number of slices and every width
(Corollary~\ref{cor:loc}). For the free particle and an arbitrary kernel the
classical amplitude is recovered in the refinement limit, at rate $p^{-M}$
(Proposition~\ref{prop:generalnu}). The path itself fluctuates: at a fixed
number $r$ of steps from the initial point its normalized deviation converges
in law to $\nu^{*(-r)}$, which for $\muf$ is the binomial law of $r$ steps of
a fair random walk (Corollary~\ref{cor:binomial}), while at the nodes of a
fixed coarse partition it returns to the classical chain
(Corollary~\ref{cor:coarse}).

\smallskip
%% REV: (R3). Asymptotic form and uniqueness of \mathcal Z.
\noindent\textbf{(R3) The prefactor in nodal coordinates}
(Section~\ref{sec:node}). If the displacements at the nodes are taken
independent, the amplitude is $e_p(aS^{(K)})\,Z^{(K)}(\beta)$ with a
position-independent factor depending on the coupling
$\beta=a\kappa\sigma^2$. Its generating function is the reciprocal of an
explicit polymer series (Theorem~\ref{thm:polymer}), and
$Z^{(K)}=\mathcal Z(K)+O(\beta^K)$ with
$\mathcal Z(K)=Z_*\lambda_*^{K-1}$ a $p$-adic analytic function of the
number of slices; $\mathcal Z$ is the unique continuous function on $\Zp$
that is asymptotic to $Z^{(K)}$, and along $K=p^M$ the prefactor converges to
$\mathcal Z(0)=1+\beta/2+\cdots$ (Theorem~\ref{thm:spectral}).

\smallskip
%% REV: (R4). Scale covariance and the Volkenborn form are added.
\noindent\textbf{(R4) Universality and the renormalized potential}
(Sections~\ref{sec:int} and~\ref{sec:diag}). For a potential $V$ supported on
$\Zp$ and given there by a convergent power series, and any kernel $\nu$ and
width $\sigma\in\Zp$, the refinement limit of the amplitude exists for
$x\ne y$ and equals
$$
U^{\infty}_{\nu,\sigma}[V](y,x)=U_{\free}(y,x)\,
e_p\big(-a\,W^*[V_\nu](x,y)\big),
$$
where $W^*$ is the perfect action of \cite{HK2} and
$$
V_\nu=-\frac1a\logp\int_{\Zp}e_p\big(-aV(\,\cdot-\tfrac{\sigma}{4}\eta)\big)\,\dd\nu(\eta)
$$
is the renormalized potential (Theorems~\ref{thm:offdiag}
and~\ref{thm:rigid}). The map $V\mapsto V_\nu$ is an isometric bijection, and
$\nu\mapsto(V\mapsto V_\nu)$ is an action of the group $\K$. For $\muf$,
$$
V_{\muf}=V+\frac{\sigma}{8}V'+\frac{a\sigma^2}{128}(V')^2+O(\sigma^3),
$$
and
$$
e_p(-aV(z))=\tfrac12\big[e_p(-aV_{\muf}(z))+e_p(-aV_{\muf}(z-\tfrac{\sigma}{4}))\big].
$$
The continuum amplitudes are multiplicative along the classical chain
(Proposition~\ref{prop:chain}). The limit extends continuously to coincident
points with value $1$, near coincident points it is governed, uniformly in
the kernel, by the Volkenborn integral of $V_\nu$
(Proposition~\ref{prop:diag}, Corollary~\ref{cor:volk}), and for a uniform
force field the limit exists on all of $\Zp\times\Zp$
(Theorem~\ref{thm:affine}).

\subsection{Physical picture}

%% REV: this subsection. The refinement statement is given in the form that is
%% proved; the role of the law of large numbers is made precise; ``one orbit''
%% is stated for a given bare potential.
The results combine into the following picture. The stationary-phase
amplitudes of \cite{HK1,HK2} are stable when fluctuations are switched on.
For the fermionic kernel the quadratic amplitudes are reproduced identically
at every partition level; for every kernel the free amplitude is reproduced
in the continuum limit; and for every kernel and every analytic potential
supported on $\Zp$ the continuum amplitude is again a perfect amplitude of
\cite{HK2}. The mechanism is arithmetic: the number of slices $p^M$ tends to
$0$ in $\Zp$. A sum of $p^M$ independent fluctuations has law $\nu^{*p^M}$,
and this law collapses onto the classical point, so that at the nodes of any
fixed coarse partition the path returns to the classical chain. Extensive
quantities, proportional to the number of slices, disappear in the same way,
so that the vacuum-energy factor $\lambda_*^{K-1}$ of the nodal scheme needs
no subtraction. Fluctuations therefore act as a law of large numbers, and not
as a central limit theorem; this is the $p$-adic counterpart of the fact that
over $\R$ the Gaussian is infinitely divisible while here only $\delta_0$ is.
What remains of the fluctuations in the continuum is local: the binomial law
of the path at a fixed number of steps from the initial point, and one
fluctuation integral at each midpoint that meets the potential.

When a potential is present the fluctuations thus have a lasting effect,
which is a renormalization of the potential. The map $V\mapsto V_\nu$ has the
form of one step of the Wilson--Polchinski renormalization group
\cite{WilsonKogut,Polchinski} for the local potential, as in hierarchical
models \cite{Dyson,BS,Meurice}: the Boltzmann weight $e_p(-aV)$ is convolved
with the law of the fluctuation field. Its expansion contains the linear term
$m_2V''$ and the nonlinear term $(m_2-m_1^2)(V')^2$ of the Polchinski
equation. Two features have no Archimedean counterpart. The transformation is
reversible, since kernels form a group and $V\mapsto V_\nu$ is an isometry, so
that no information is lost and the bare potential is recovered from the
amplitudes at unit separation. And the choice of the kernel is exactly a
change of renormalization scheme in the sense of Stueckelberg and Petermann
\cite{StPet}: for a given bare potential, the continuum amplitudes of all
kernels form one orbit of $\K$ on the perfect actions of \cite{HK2}.

The present paper thus adds the fluctuation layer to the tree-level theory of
\cite{HK1,HK2}. Setting $\nu=\delta_0$ or $\sigma=0$ returns the
constructions below to those papers.

\subsection{Organization}

Section~\ref{sec:setting} recalls $p$-adic numbers, bounded measures and the
propagator of \cite{HK1}, and defines the propagator with a fluctuation
kernel. Section~\ref{sec:kernels} studies the group of kernels and the
fermionic measure. Section~\ref{sec:lattice} relates $\muf$ to the caustic
lattice and proves the absence of caustics. Sections~\ref{sec:quad}
and~\ref{sec:node} treat quadratic actions in conditional and in nodal
coordinates. Sections~\ref{sec:int} and~\ref{sec:diag} treat potentials.
Section~\ref{sec:disc} discusses the results and further directions.

\section{Preliminaries}\label{sec:setting}

This section collects the facts from $p$-adic analysis used below, recalls
the finite-partition propagator of \cite{HK1}, and introduces the propagator
with a fluctuation kernel (Definition~\ref{def:prop}), the object studied in
the rest of the paper.

\subsection{$p$-adic numbers}

Let $p$ be an odd prime. Every non-zero rational number can be written as
$x=p^{v}\,u/w$ with integers $u,w$ prime to $p$; the integer $v=v_p(x)$ is the
\emph{$p$-adic valuation} of $x$, and
$$
\abs{x}:=p^{-v_p(x)},\qquad \abs{0}:=0,
$$
is the \emph{$p$-adic norm}. It is multiplicative and satisfies the strong
triangle inequality $\abs{x+y}\le\max\{\abs{x},\abs{y}\}$, with equality when
$\abs{x}\ne\abs{y}$. The field $\Qp$ of \emph{$p$-adic numbers} is the
completion of $\Q$ for this norm. Every non-zero $x\in\Qp$ has a unique
expansion $x=p^{v}\sum_{j\ge0}a_jp^j$ with digits $a_j\in\{0,\dots,p-1\}$ and
$a_0\ne0$. The unit ball $\Zp=\{x\in\Qp:\abs{x}\le1\}$ is the ring of
\emph{$p$-adic integers}; it is compact, it is the closure of $\N$, and for
each $L\ge0$ it is the disjoint union of the $p^L$ balls $h+p^L\Zp$,
$0\le h<p^L$, each of which is open and closed. The norm extends uniquely to
an algebraic closure of $\Qp$, and the completion of this closure is the field
$\Cp$ of \emph{$p$-adic complex numbers}; it is complete and algebraically
closed, and its value group is $p^{\Q}$. We write
$\OO=\{z\in\Cp:\abs{z}\le1\}$. See \cite{Koblitz,Robert,Schikhof}.

Three consequences of the strong triangle inequality are used constantly. A
series in $\Cp$ converges if and only if its terms tend to zero. Ordinary
integers are small: $\abs{n}\le1$ for $n\in\Z$, and $p^M\to0$ as
$M\to\infty$. And since $p$ is odd, $2$ is a unit, $\abs{2}=1$.

\subsection{Exponential and trigonometric functions}

%% REV: the footnote on the closed disc is removed; the exact domain of
%% convergence of e_p is stated in the text.
Put $\rp:=p^{-1/(p-1)}$ and $\Ep:=\{z\in\Cp:\abs{z}<\rp\}$. By Legendre's
formula $v_p(n!)=(n-S_p(n))/(p-1)$, where $S_p(n)$ is the sum of the digits of
$n$ in base $p$; hence $\abs{z^n/n!}\le\abs{z}\,(\abs{z}/\rp)^{n-1}$. The
series
$$
e_p(z)=\sum_{n\ge0}\frac{z^n}{n!},\qquad
\sinp z=\sum_{n\ge0}\frac{(-1)^nz^{2n+1}}{(2n+1)!},\qquad
\cosp z=\sum_{n\ge0}\frac{(-1)^nz^{2n}}{(2n)!}
$$
converge on $\Ep$, and $\logp(1+w)=\sum_{n\ge1}(-1)^{n-1}w^n/n$ converges for
$\abs{w}<1$. The disc $\Ep$ is exactly the domain of convergence of $e_p$:
for $\abs z\ge\rp$ and $n=p^j$ one has
$\abs{z^n/n!}=\rp\,(\abs z/\rp)^{p^j}\ge\rp$. On $\Ep$ one has
$e_p(z_1+z_2)=e_p(z_1)e_p(z_2)$ and
\begin{equation}\label{eq:isom}
\abs{e_p(z)-1}=\abs{z},\qquad \abs{\sinp z}=\abs{z},\qquad
\abs{\cosp z-1}=\abs{z}^2,
\end{equation}
and $e_p$ and $\logp$ are mutually inverse isometries between $\Ep$ and
$1+\Ep$ \cite{Robert,Schikhof}. The addition theorems for $\sinp$ and $\cosp$
hold as identities of power series. For $a\in\Cp^\times$ the \emph{character}
$\chi_a(u):=e_p(au)$ is defined for $\abs{au}<\rp$; the parameter $a$ plays
the role of $1/\hbar$.

\subsection{Bounded measures and the Tate algebra}

A \emph{bounded measure} on $\Zp$ is a finitely additive $\Cp$-valued function
$\nu$ on the compact-open subsets of $\Zp$ with
$\norm{\nu}:=\sup_U\abs{\nu(U)}<\infty$. Every continuous
$f\colon\Zp\to\Cp$ is integrable as a limit of Riemann sums, and
$\abs{\int f\,\dd\nu}\le\norm{\nu}\sup\abs{f}$
\cite{Koblitz,Schikhof,vanRooij}. We write $\nu(f)=\int_{\Zp}f\,\dd\nu$ and
$m_k(\nu)=\nu(\eta^k)$ for the moments. By Mahler's theorem \cite{Mahler} the
binomial functions $\binom{\eta}{k}$ form an orthonormal basis of the space of
continuous functions on $\Zp$: every such $f$ is $\sum_ka_k\binom{\eta}{k}$
with $a_k\to0$ and $\sup\abs{f}=\max_k\abs{a_k}$. The \emph{Amice transform}
\cite{Amice}
$$
A_\nu(T)=\int_{\Zp}(1+T)^\eta\,\dd\nu(\eta)=\sum_{k\ge0}\nu\Big(\binom{\eta}{k}\Big)T^k
$$
identifies bounded measures with power series with bounded coefficients,
$\norm{\nu}$ with the supremum of the coefficients, and the convolution
$(\nu*\nu')(f)=\iint f(\eta+\eta')\,\dd\nu(\eta)\dd\nu'(\eta')$ with the
product of power series. A bounded measure is determined by its moments,
since polynomials are dense. For bounded measures $\nu_1,\dots,\nu_n$ the
product measure on $\Zp^n$ is bounded with norm $\prod\norm{\nu_i}$, and
iterated integrals of continuous functions may be taken in any order.

The \emph{Tate algebra} $\T=\Cp\langle z\rangle$ consists of the power series
$f=\sum_ja_jz^j$ with $a_j\to0$. With the Gauss norm
$\norm{f}=\max_j\abs{a_j}=\sup_{z\in\OO}\abs{f(z)}$ it is a Banach algebra
with multiplicative norm. Its elements are Lipschitz,
$\abs{f(z)-f(z')}\le\norm{f}\abs{z-z'}$ on $\OO$, and a non-zero element has
finitely many zeros in $\OO$. If $\norm{f}<\rp$ then $e_p(f)\in\T$ and
$\norm{e_p(f)-e_p(g)}=\norm{f-g}$ for $\norm{f},\norm{g}<\rp$; similarly for
$\logp$ on $1+\{\norm{\cdot}<\rp\}$.

\subsection{The finite-partition propagator}\label{ssec:HK}

We recall the construction of \cite{HK1}. Let $t\in\Qp$ with
$\abs{t}=p^{-N-1}$ for an integer $N\ge0$. Zelenov's partition
\cite{Zelenov} divides the segment into $K=p^{N-n}$ subsegments of $p$-adic
length $p^n$, and one sets $\varepsilon_n=p^n$, so that $K\varepsilon_n=p^N$.
With $x_0=x$, $x_K=y$, the discrete action of a particle of mass $m$ in a
potential $V$ on the $i$-th slice is \cite[Eq.~(11)]{HK1}
\begin{equation}\label{eq:slice}
S[i,i+1]=\frac{m}{2}\,\frac{(x_{i+1}-x_i)^2}{\varepsilon_n}
-V\Big(\frac{x_i+x_{i+1}}{2}\Big),
\end{equation}
and the $n$-th propagator is the multiple integral \cite[Eq.~(13)]{HK1}
\begin{equation}\label{eq:HK13}
\begin{aligned}
U^{(n)}(y,t;x,t_0)=\int_{\Qp}\!\!\cdots\!\int_{\Qp}
\chi_a\Big(\sum_{i=0}^{K-1}S[i,i+1]\Big)\,
&\dd\delta_{\frac{x_0+x_2}{2}}(x_1)\,
\dd\delta_{\frac13x_0+\frac23x_3}(x_2)\\
&\cdots
\dd\delta_{\frac1Kx_0+\frac{K-1}{K}x_K}(x_{K-1}).
\end{aligned}
\end{equation}
The centre of the $r$-th Dirac measure is
\begin{equation}\label{eq:centre}
d_r=\frac{1}{r+1}\,x_0+\frac{r}{r+1}\,x_{r+1},
\end{equation}
which is the stationary point of the free action of the first $r+1$ slices
with $x_0$ and $x_{r+1}$ fixed; this is the content of the completions of the
square in \cite[Eqs.~(15)--(17)]{HK1}. For the free particle the result is
\eqref{eq:introfree} for every $n$ \cite[Eq.~(17)]{HK1}. As shown in
\cite[Definition~2.2 and Lemma~2.3]{HK2}, the iterated integral
\eqref{eq:HK13} evaluates the total action on the chain
$\xi_r=x+\frac rK(y-x)$.
%% REV: the next sentence is new.
The character is applied to the total action, and the propagator is defined
whenever $a$ times the total action lies in $\Ep$
\cite[Definition~2.4]{HK2}; we use this form of the construction throughout.
We write $M:=N-n$, so that $K=p^M$, and refinement is the limit $M\to\infty$.

\subsection{Fluctuation kernels}

Over $\R$ the fluctuations around the classical path are integrated against
Lebesgue measure, with a Gaussian weight supplied by the kinetic term. The
next two propositions show that neither ingredient is available for
$\Cp$-valued amplitudes; they lead to the class of measures of
Definition~\ref{def:adm}.

\begin{proposition}\label{prop:nohaar}
There is no non-zero bounded translation-invariant $\Cp$-valued measure on
$\Qp$ or on $\Zp$.
\end{proposition}

\begin{proof}
Invariance gives $\mu(\Zp)=p^{j}\mu(p^j\Zp)$, hence
$\abs{\mu(p^j\Zp)}=p^{j}\abs{\mu(\Zp)}$ for all $j\ge0$; boundedness forces
$\mu(\Zp)=0$, and likewise for every ball. See \cite{Schikhof,vanRooij} and
\cite[Section~2.2]{HK2}.
\end{proof}

\begin{proposition}\label{prop:complement}
Let $\Lambda\in\Cp^\times$, and let $g_{2k}=(2k-1)!!\,(-\Lambda)^{-k}$,
$g_{2k+1}=0$, be the Gaussian moments determined by the Schwinger--Dyson
recursion $\Lambda g_{n+1}+n\,g_{n-1}=0$, $g_0=1$, of the weight
$e_p(\Lambda\eta^2/2)$.
\begin{enumerate}
\item The character $\eta\mapsto e_p(\Lambda\eta^2/2)$ is defined on $\Zp$ if
and only if $\abs{\Lambda}<\rp$.
\item The sequence $(g_{n})$ is bounded if and only if $\abs{\Lambda}>\rp$.
\end{enumerate}
In particular, when the character is defined there is no bounded measure on
$\Zp$ with moments $g_n$.
\end{proposition}

%% REV: part (1) refers to the exact domain of convergence of e_p.
\begin{proof}
(1) Since $\abs{2}=1$ and $e_p$ converges exactly on $\Ep$, the value at
$\eta=1$ is defined if and only if $\abs\Lambda<\rp$, and then so are all
values on $\Zp$. For (2), since $p$ is odd,
$(2k-1)!!=(2k)!/(2^kk!)$ and Legendre's formula give
$v_p(g_{2k})=\big(k+S_p(k)-S_p(2k)\big)/(p-1)-k\,v_p(\Lambda)$. If
$v_p(\Lambda)\ge1/(p-1)$, take $k=1+p+\dots+p^{j-1}$; then $S_p(k)=j$,
$S_p(2k)=2j$, and
$v_p(g_{2k})\le(k-j)/(p-1)-k/(p-1)=-j/(p-1)\to-\infty$. If
$v_p(\Lambda)=1/(p-1)-\delta$ with $\delta>0$, then
$S_p(2k)\le2S_p(k)$ and $S_p(k)\le(p-1)(1+\log_pk)$ give
$v_p(g_{2k})\ge k\delta-1-\log_pk\to+\infty$. The last assertion holds because
the moments of a bounded measure on $\Zp$ are bounded.
\end{proof}

Proposition~\ref{prop:complement} is the form taken here by the unboundedness
of the $p$-adic Gaussian distribution \cite{EK}. Together with
Proposition~\ref{prop:nohaar} it shows that the law of the fluctuations is a
datum independent of the action.

\begin{definition}\label{def:adm}
A \emph{fluctuation kernel} is a bounded measure $\nu$ on $\Zp$ with
$\nu(\Zp)=1$ and $\norm{\nu}=1$. The set of fluctuation kernels is denoted by
$\K$. For $d,w\in\Cp$ we write $\nu_{d,w}$ for the image of $\nu$ under
$\eta\mapsto d+w\eta$, so that $\nu_{d,w}(f)=\int_{\Zp}f(d+w\eta)\,\dd\nu(\eta)$.
\end{definition}

The measure $\nu_{d,w}$ has centre $d$ and width $w$, and
$\nu_{d,0}=(\delta_0)_{d,w}=\delta_d$.

\begin{definition}\label{def:prop}
Let $S(u,v)$ be a slice action, $K\ge1$, $\nu\in\K$, and let $d_r(\cdot)$
$(1\le r\le K-1)$ be affine functions and $w_r\in\Cp$. Put $X_0=x$, $X_K=y$
and, for $r=K-1,\dots,1$,
\begin{equation}\label{eq:recX}
X_r=d_r(X_{r+1})+w_r\,\eta_r .
\end{equation}
The \emph{propagator with fluctuation kernel $\nu$} is
\begin{equation}\label{eq:defU}
U^{(K)}_{\nu}(y,x)=\int_{\Zp^{K-1}}
\chi_a\Big(\sum_{i=0}^{K-1}S(X_i,X_{i+1})\Big)\,
\dd\nu(\eta_1)\cdots\dd\nu(\eta_{K-1}),
\end{equation}
whenever the argument of $\chi_a$ lies in its domain for all
$\eta\in\Zp^{K-1}$.
\end{definition}

In the notation of \eqref{eq:HK13}, the measure $\dd\delta_{d_r}(x_r)$ has
been replaced by $\dd\nu_{d_r,w_r}(x_r)$. For $\nu=\delta_0$, the slice action
\eqref{eq:slice} and the centres \eqref{eq:centre}, the definition reduces to
\eqref{eq:HK13} in the form of \cite[Definition~2.2]{HK2}.

\section{Fluctuation kernels and the fermionic measure}\label{sec:kernels}

%% REV: the description of the role of Theorem 3.2.
We now study the set $\K$ of fluctuation kernels in its own right. Three
facts are used in the sequel. First, $\K$ is a group acting isometrically on
the Tate algebra (Lemma~\ref{lem:group}); this is the source of the
reversible renormalization group of Section~\ref{sec:int}. Second, the
convolution powers $\nu^{*p^M}$ collapse onto $\delta_0$
(Theorem~\ref{thm:lln}); this determines the law of the fluctuating path
under refinement (Corollaries~\ref{cor:binomial} and~\ref{cor:coarse}), and
the arithmetic fact behind it, $p^M\to0$ in $\Zp$, drives all the refinement
limits of Sections~\ref{sec:quad}--\ref{sec:diag}. Third, within the
Bernoulli family the fermionic measure is singled out by reflection symmetry
(Proposition~\ref{prop:select}).

\subsection{The group of kernels}

For $f=\sum_ja_jz^j\in\T$ let $\partial^{[k]}f=\sum_j\binom jka_jz^{j-k}$
denote the $k$-th divided derivative; $\norm{\partial^{[k]}f}\le\norm{f}$ and
$\norm{\partial^{[k]}f}\to0$ as $k\to\infty$.

\begin{lemma}\label{lem:group}
\begin{enumerate}
\item The Amice transform identifies $\K$ with $1+T\OO[[T]]$. In particular
$\K$ is an abelian group under convolution, with unit $\delta_0$.
\item For $\nu\in\K$ and $\alpha\in\Zp$ the series
$\sum_{j\ge0}\binom{\alpha}{j}(A_\nu-1)^j$ is the Amice transform of a kernel
$\nu^{*\alpha}$. The map $\alpha\mapsto\nu^{*\alpha}$ is a homomorphism
$\Zp\to\K$ extending the convolution powers, and
$\alpha\mapsto\nu^{*\alpha}(f)$ is continuous for every continuous $f$.
\item For $h\in\OO$ and $f\in\T$ put
$(\Theta^h_\nu f)(z)=\int_{\Zp}f(z-h\eta)\,\dd\nu(\eta)$. Then
\begin{equation}\label{eq:Theta}
\Theta^h_\nu f=\sum_{k\ge0}(-h)^k\,m_k(\nu)\,\partial^{[k]}f,
\end{equation}
$\Theta^h_\nu$ is a linear isometric bijection of $\T$ with
$\Theta^h_\nu1=1$, and
$\Theta^h_\nu\Theta^h_{\nu'}=\Theta^h_{\nu*\nu'}$.
\end{enumerate}
\end{lemma}

\begin{proof}
(1) The conditions $\nu(\Zp)=1$ and $\norm{\nu}=1$ mean $A_\nu(0)=1$ and
$A_\nu\in\OO[[T]]$, and $1+T\OO[[T]]$ is a group under multiplication. (2)
Write $B=A_\nu-1\in T\OO[[T]]$. The coefficient of $T^k$ in the series is the
finite sum $\sum_{j\le k}\binom{\alpha}{j}\,[T^k]B^j$; here
$\binom{\alpha}{j}$ is an integer-valued polynomial of $\alpha$, hence lies
in $\OO$ for $\alpha\in\Zp$, and $[T^k]B^j\in\OO$; this gives the
homomorphism property by continuity from $\alpha\in\N$, and for
$f=\sum_ka_k\binom\eta k$ the function
$\alpha\mapsto\nu^{*\alpha}(f)=\sum_ka_k[T^k]A_\nu^{\alpha}$ is a uniform limit
of continuous functions. (3) Taylor's formula
$f(z-h\eta)=\sum_k(-h\eta)^k\partial^{[k]}f(z)$ converges uniformly in
$\eta\in\Zp$, which gives \eqref{eq:Theta} and
$\norm{\Theta^h_\nu f}\le\norm f$. The composition rule follows from the
definition of convolution, $\Theta^h_{\delta_0}$ is the identity, and so
$\Theta^h_{\nu^{*(-1)}}$ is an inverse of norm at most one.
\end{proof}

\subsection{The law of large numbers}

In the time-sliced theory the deviation of a path from the classical chain
is a sum of up to $p^M$ independent displacements (see \eqref{eq:dev}
below), so that its law is a convolution power of $\nu$. The following
theorem describes these powers as $M\to\infty$.

\begin{theorem}\label{thm:lln}
Let $\nu\in\K$, $M\ge0$, and let $f=\sum_{k\ge0}a_k\binom{\eta}{k}$ be
continuous on $\Zp$. Then
$$
\Big\lvert\int_{\Zp}f\,\dd\nu^{*p^M}-f(0)\Big\rvert_p\le
\sup_{k\ge1}\,\abs{a_k}\min\{1,\,k\,p^{-M}\}.
$$
In particular $\nu^{*p^M}\to\delta_0$ weakly as $M\to\infty$.
\end{theorem}

\begin{proof}
Write $A_\nu=1+B$ with $B\in T\OO[[T]]$. Then
$A_\nu^{p^M}-1=\sum_{j\ge1}\binom{p^M}{j}B^j$, the series $B^j$ has order at
least $j$, and $v_p\binom{p^M}{j}=M-v_p(j)$ for $1\le j\le p^M$. Hence the
coefficient of $T^k$ has norm at most
$\max_{1\le j\le k}p^{-M}\abs{j}^{-1}\le k\,p^{-M}$, and it has norm at most
$1$. Since $\nu^{*p^M}(f)-f(0)=\sum_{k\ge1}a_k[T^k]A_\nu^{p^M}$, the bound
follows, and it tends to zero because $a_k\to0$.
\end{proof}

\begin{corollary}\label{cor:div}
\begin{enumerate}
\item If $\nu\in\K$ has a convolution root of order $p^n$ in $\K$ for every
$n\ge1$, then $\nu=\delta_0$.
\item For every $\nu\in\K$ and $r\in\Z$, $\nu^{*(p^M-r)}\to\nu^{*(-r)}$
weakly as $M\to\infty$.
\end{enumerate}
\end{corollary}

\begin{proof}
(1) If $\nu=\rho_n^{*p^n}$ with $\rho_n\in\K$, the proof of
Theorem~\ref{thm:lln} gives $\abs{[T^k]A_\nu}\le k\,p^{-n}$ for all $n$ and
$k\ge1$. (2) follows from Lemma~\ref{lem:group}(2).
\end{proof}

%% REV: the last sentences of this remark.
\begin{remark}\label{rem:lln}
Over $\R$ the sum of $n$ independent variables of mean $\bar\eta$ is
concentrated near $n\bar\eta$ with spread of order $\sqrt n$, and the central
limit theorem and the infinite divisibility of the Gaussian are the basis of
Wiener measure. Here the number of summands $p^M$ tends to zero in $\Zp$, the
sum is concentrated at the origin, and only $\delta_0$ is infinitely
$p$-divisible. Corollary~\ref{cor:div}(1) characterizes the atomic kernel of
\cite{HK1}: it is the only kernel whose level-$M$ law is the $p$-fold
convolution of a level-$(M+1)$ law for all $M$. This is the measure-theoretic
counterpart of the partition independence of \eqref{eq:introfree}
established in \cite[Lemma~2.3]{HK2}. A non-atomic kernel is attached to a
partition level, and Theorem~\ref{thm:lln} governs the law of its sums under
refinement.
\end{remark}

\subsection{Inverses of Bernoulli laws}

We now exhibit an explicit one-parameter family of kernels that contains the
fermionic measure. Since $\K$ is a group, the convolution inverse of an
elementary random-walk step is again a kernel.

For $c\in\Cp$ let $b_c=(1-c)\delta_0+c\,\delta_1$ be the Bernoulli law, with
Amice transform $1+cT$. Let $\iota(\eta)=-\eta$ and $\varrho(\eta)=-1-\eta$.

\begin{proposition}\label{prop:family}
The measure $b_c$ has a bounded convolution inverse if and only if $c\in\OO$.
For $c\in\OO$ let $\nu_c:=b_c^{*(-1)}$. Then:
\begin{enumerate}
\item $\nu_c\in\K$, $A_{\nu_c}=(1+cT)^{-1}$, and $\nu_c$ is the unique
bounded measure with
\begin{equation}\label{eq:funeq}
(1-c)\int f(\eta)\,\dd\nu(\eta)+c\int f(\eta+1)\,\dd\nu(\eta)=f(0)
\end{equation}
for all continuous $f$.
\item For $c\ne1$ put $q=c/(c-1)$. Then
$\nu_c(h+p^L\Zp)=(1-q)\,q^h/(1-q^{p^L})$ for $0\le h<p^L$.
\item $\varrho_*\nu_c=\nu_{1-c}$; equivalently
$\iota_*\nu_c=\delta_1*\nu_{1-c}$.
\item For $t\in\Ep$,
$\int e_p(t\eta)\,\dd\nu_c(\eta)=\big(1-c+c\,e_p(t)\big)^{-1}$. Hence
$m_1=-c$, $m_2=c(2c-1)$ and $m_2-m_1^2=-c(1-c)$.
\item For $r\in\N$, $\nu_c^{*(-r)}=b_c^{*r}
=\sum_{k=0}^r\binom rkc^k(1-c)^{r-k}\delta_k$.
\end{enumerate}
\end{proposition}

%% REV: the proof that q^{p^L}\ne 1 is replaced by a one-line argument.
\begin{proof}
The series $(1+cT)^{-1}=\sum(-c)^kT^k$ has bounded coefficients if and only if
$\abs c\le1$, and then it lies in $1+T\OO[[T]]$. Equation \eqref{eq:funeq}
is $b_c*\nu=\delta_0$, which gives (1). For (2), iterate \eqref{eq:funeq} in
the form $\nu_c(f)=(1-q)f(0)+q\,\nu_c(f(\cdot+1))$ to obtain
$\nu_c(f)=(1-q)\sum_{k<n}q^kf(k)+q^n\nu_c(f(\cdot+n))$, and apply it with
$n=p^L$ to the indicator of $h+p^L\Zp$. Here $q^{p^L}\ne1$: one has
$q-1=1/(c-1)$, hence $\abs{q-1}=\abs{c-1}^{-1}\ge1$, whereas every root of
unity $\zeta$ of $p$-power order satisfies $\abs{\zeta-1}<1$. For (3),
the Amice transform of $\varrho_*\nu$ is
$(1+T)^{-1}A_\nu(-T/(1+T))$, which for $\nu=\nu_c$ equals
$(1+(1-c)T)^{-1}$. For (4), $e_p(t\eta)=(1+T)^\eta$ with $T=e_p(t)-1$,
$\abs T<1$. (5) is clear.
\end{proof}

The member $c=\frac12$ of the family is the fermionic measure
\eqref{eq:introfermi}. We record its properties, in particular the two
reflection principles \textup{(R$\tfrac12$)} and \textup{(R$0$)} on which the
later sections rest.

\begin{corollary}\label{cor:fermi}
Let $\muf:=\nu_{1/2}$ and $I(f):=\int_{\Zp}f\,\dd\muf$. Then:
\begin{enumerate}
\item $\muf(h+p^L\Zp)=(-1)^h$ for $0\le h<p^L$, and every ball has measure of
norm one. Moreover,
$I(f)=\lim_{L\to\infty}\sum_{k=0}^{p^L-1}(-1)^kf(k)$.
\item $I(f(\cdot+1))+I(f)=2f(0)$.
\item \textup{(R$\tfrac12$)} $I(f\circ\varrho)=I(f)$: $\muf$ is symmetric about
$-\frac12$.
\item \textup{(R$0$)} $I(f)=f(0)$ for every even $f$; equivalently
$\frac12(\muf+\iota_*\muf)=\delta_0$, and $m_{2k}(\muf)=0$ for $k\ge1$.
\item $\int e_p(t\eta)\,\dd\muf=2/(e_p(t)+1)$ and
$\int e_p\big(t(\eta+\tfrac12)\big)\dd\muf=2/(e_p(t/2)+e_p(-t/2))$. The moments
are the Euler numbers $m_n(\muf)=E_n(0)$: $m_1=-\frac12$, $m_3=\frac14$,
$m_5=-\frac12$, and the first cumulants are $-\frac12$, $-\frac14$, $0$,
$\frac18$.
\end{enumerate}
\end{corollary}

\begin{proof}
(1)--(3) and (5) are Proposition~\ref{prop:family} with $c=\frac12$, $q=-1$.
For (4), if $f$ is even then $f(\varrho(\eta))=f(\eta+1)$, so (2) and (3) give
$2I(f)=2f(0)$.
\end{proof}

The measure $\muf$ requires $p$ odd: for $p=2$ the law $b_{1/2}$ has no
bounded inverse. The next proposition shows that the two reflection
principles single out $\muf$ within the family.

\begin{proposition}\label{prop:select}
Let $c\in\OO$.
\begin{enumerate}
\item $\nu_c$ is invariant under a reflection $\eta\mapsto b-\eta$,
$b\in\Zp$, if and only if $c\in\{0,\frac12,1\}$, with $b=0,-1,-2$
respectively.
\item The even part $\frac12(\nu_c+\iota_*\nu_c)$ equals $\delta_0$ if and
only if $c\in\{0,\frac12\}$.
\end{enumerate}
Since $\nu_0=\delta_0$ and $\nu_1=\delta_{-1}$, the fermionic measure is the
only non-atomic member of the family that is reflection invariant, and the
only non-atomic member whose even part is $\delta_0$.
\end{proposition}

\begin{proof}
(1) The image of $\nu_c$ under $\eta\mapsto b-\eta$ has Amice transform
$(1+T)^{b+1}/(1+(1-c)T)$. Invariance means
$(1+T)^{b+1}=(1+(1-c)T)/(1+cT)$. Both sides have constant term $1$, so this
is equivalent to the equality of logarithmic derivatives, that is, to
$(b+1)(1+(1-c)T)(1+cT)=(1-2c)(1+T)$. Comparing coefficients gives
$b+1=1-2c$ and $(b+1)c(1-c)=0$. (2) The even part has transform
$\frac12\big[(1+cT)^{-1}+(1+T)(1+(1-c)T)^{-1}\big]$, which equals $1$ if and
only if $c=2c(1-c)$.
\end{proof}

\begin{remark}\label{rem:names}
For $c\ne1$ the measure $\nu_c$ is $(1-q)$ times the measure
$\mu_q(h+p^L\Zp)=q^h/(1-q^{p^L})$ used by Koblitz \cite{Kob79}, and
T.~Kim's fermionic $q$-integral $I_{-q}$ \cite{TKim07} is $\nu_c$ with
$c=q/(1+q)$. The reflection $\varrho$ acts by $q\mapsto1/q$, with the two
fixed points $q=1$, where the family degenerates to the unbounded Volkenborn
functional \cite{Volkenborn}, and $q=-1$, the fermionic measure. By
Lemma~\ref{lem:group}(2) the convolution powers $\muf^{*\alpha}$,
$\alpha\in\Zp$, form a one-parameter group through $\muf$ whose moments are
the Euler numbers of order $\alpha$ \cite{Cohen}.
\end{remark}

\begin{remark}\label{rem:linear}
Product kernels are not invariant under unimodular linear substitutions: for
$\muf\otimes\muf$ one has $\iint(\eta_1+\eta_2)^2=2m_2+2m_1^2=\frac12$, while
$m_2(\muf)=0$. Over $\R$ the passage from the positions at the nodes to the
conditional displacements of the Gel'fand--Yaglom recursion is such a
substitution and leaves Lebesgue measure unchanged. Here the coordinates in
which the fluctuations are independent are part of the model. The conditional
coordinates of Definition~\ref{def:prop} are those of \cite{HK1}, whose
measures are conditional; they are studied in Section~\ref{sec:quad}.
Independent displacements at the nodes are studied in
Section~\ref{sec:node}.
\end{remark}

\section{The alternating lattice: Maslov signs and the absence of
caustics}\label{sec:lattice}

This section explains the origin of the fermionic kernel in the physics of
caustics, and it supplies three tools for the sequel: the reflection principle
\textup{(R$0$)}, which drives the exactness theorem of
Section~\ref{sec:quad}; the reflection principle \textup{(R$\tfrac12$)}, whose
centre $-\frac12$ produces the vacuum factor $\lambda_*$ of
Section~\ref{sec:node}; and the estimate $\abs{s_r}=\abs r$ for the
Gel'fand--Yaglom solution.

\subsection{The Archimedean side}

For the harmonic oscillator of frequency $\omega$ one has
$$
-\frac{\partial^2S_{\mathrm{cl}}}{\partial x\,\partial y}
=\frac{m\omega}{\sin\omega T},
$$
and the partial fraction expansion of the cosecant reads
\begin{equation}\label{eq:csc}
\frac{m\omega}{\sin\omega T}=\sum_{k\in\Z}(-1)^k\,\frac{m}{T-kT_c},\qquad
T_c=\frac{\pi}{\omega}.
\end{equation}
Each term is the Van Vleck determinant $m/T$ of the free particle with the
origin of time moved to the $k$-th caustic, and the sign $(-1)^k=e^{-i\pi k}$
is the square of the Maslov phase $e^{-i\pi k/2}$ in \eqref{eq:VVM}. The
fluctuation determinant of the oscillator is thus the distribution
$\sum_k(-1)^k\delta_k$ on the caustic lattice, paired with the free
determinant. In the lattice variable its moments are
$$
\mathsf M_n(x):=\sum_{k\in\Z}\frac{(-1)^k}{(x-k)^{n+1}}
=\sum_{j\ge0}\frac{(-1)^j}{(x+j)^{n+1}}
+(-1)^n\sum_{j\ge0}\frac{(-1)^j}{(1-x+j)^{n+1}},
$$
with symmetric summation for $n=0$.

\begin{proposition}\label{prop:real}
For $x\in\R\setminus\Z$ and $n\ge0$,
$\mathsf M_n(x)=\pi^{n+1}Q_n(\cot\pi x)/\sin\pi x$, where $Q_0=1$ and
$(n+1)Q_{n+1}(u)=u\,Q_n(u)+(1+u^2)Q_n'(u)$. In particular $\mathsf M_n(x)$
has poles exactly at the lattice points, and for rational $x$ it is
$\pi^{n+1}$ times an algebraic number.
\end{proposition}

\begin{proof}
$\mathsf M_0(x)=\pi/\sin\pi x$ is \eqref{eq:csc}, and
$\mathsf M_{n+1}=-(n+1)^{-1}\,\dd\mathsf M_n/\dd x$.
\end{proof}

\subsection{The $p$-adic side}

By Corollary~\ref{cor:fermi}(1) the one-sided alternating sums over
$0\le k<p^L$ converge $p$-adically to the integral against $\muf$. No Abel
summation is needed, and $\muf$ is the completion of the lattice of Maslov
signs. The two halves of $\mathsf M_n$ become integrals, and their sum is
governed by \textup{(R$\tfrac12$)}.

\begin{proposition}\label{prop:padicvanish}
For $x\in\Cp$ with $\abs x>1$ and $n\ge0$,
$$
\mathsf M^{(p)}_n(x):=\int_{\Zp}\frac{\dd\muf(\eta)}{(x+\eta)^{n+1}}
+(-1)^n\int_{\Zp}\frac{\dd\muf(\eta)}{(1-x+\eta)^{n+1}}=0 .
$$
\end{proposition}

\begin{proof}
By \textup{(R$\tfrac12$)}, we have
$$\int(1-x+\eta)^{-n-1}\dd\muf=\int(-x-\eta)^{-n-1}\dd\muf
=(-1)^{n+1}\int(x+\eta)^{-n-1}\dd\muf.$$
\end{proof}

%% REV: the notation of [KH12] is recalled, and the interpretation is stated
%% for the domain |x|_p>1 of the proposition.
We use the notation of \cite{KH12}: $x=\omega_v(x)\langle x\rangle$ for
$x\in\Cp^\times$, with $\abs{\langle x\rangle-1}<1$, and
$\zeta_{p,E}(s,x)=\int_{\Zp}\langle x+\eta\rangle^{1-s}\dd\muf(\eta)$ is the
$p$-adic Hurwitz-type Euler zeta function. For $\abs x>1$ and $\eta\in\Zp$
one has $\omega_v(x+\eta)=\omega_v(x)$, so that the first integral equals
$\omega_v(x)^{-(n+1)}\zeta_{p,E}(n+2,x)$ and the second is the same expression
at $1-x$; Proposition~\ref{prop:padicvanish} is the reflection formula
for $\zeta_{p,E}$ at the integers $s=n+2$. Over $\R$ the two halves add up to
the Van Vleck determinant, with its poles at the caustics. In the $p$-adic
domain $\abs x>1$, where both integrals are analytic, they cancel
identically: the alternating lattice carries the Maslov signs and no
determinant. The corresponding statement for the Gel'fand--Yaglom solution
itself is the following.

\subsection{Absence of caustics}

Let $\theta\in\Ep$ and, for integers $r\ge0$,
\begin{equation}\label{eq:sr}
\begin{aligned}
s_r:=\frac{\sinp(r\theta)}{\sinp\theta}\ \ (\theta\ne0),\qquad
s_r:=r\ \ (\theta=0),\\
C_r:=\cosp(r\theta),\qquad C:=C_1 .
\end{aligned}
\end{equation}
Then $s_0=0$, $s_1=1$, $s_{r+1}=2C\,s_r-s_{r-1}$, and
$s_{r+1}=C\,s_r+C_r$.

\begin{proposition}\label{prop:caustic}
The function $\sinp$ has no zero in $\Ep\setminus\{0\}$, and
$\abs{s_r}=\abs r$ for all $r\ge1$. In particular $s_r\ne0$ for every
$r\ge1$, and $\abs{s_rs_{r+1}}\le1$.
\end{proposition}

\begin{proof}
By \eqref{eq:isom}, $\abs{\sinp(r\theta)}=\abs{r\theta}$ and
$\abs{\sinp\theta}=\abs\theta$; both arguments lie in $\Ep$, because
$\abs{r\theta}\le\abs\theta<\rp$ as $\abs r\le1$.
\end{proof}

%% REV: the absence of caustics is a property of the recursion.
Over $\R$ the pivot $s_K=\sin(K\theta)/\sin\theta$ vanishes when
$K\theta\in\pi\Z$, and the Gel'fand--Yaglom recursion breaks down at these
caustics. Here the recursion can be run for every number of slices, in
agreement with \cite[Theorem~5.4]{HK2}. This is a property of the recursion
and holds for every fluctuation kernel; the fermionic kernel enters through
the two reflection principles.

\section{Quadratic actions: exactness of the classical
amplitude}\label{sec:quad}

We now evaluate the propagator of Definition~\ref{def:prop} for quadratic
slice actions, which cover the free particle and the harmonic oscillator of
\cite{HK1,HK2}. The plan follows the Gel'fand--Yaglom procedure: a completion
of the square (Lemma~\ref{lem:telescope}) separates the classical action from
the fluctuation action mode by mode (Lemma~\ref{lem:structure}), and the
integral over each mode is a single function $\Phi_\nu$ of the kernel
(Theorem~\ref{thm:select}).

\subsection{Slice actions of Mehler type}

Let $\kappa\in\Cp^\times$ and $\theta\in\Ep$, and consider the slice action
\begin{equation}\label{eq:mehler}
S(u,v)=\frac{\kappa}{2}\big[C\,(u^2+v^2)-2uv\big],\qquad C=\cosp\theta .
\end{equation}
For $\theta=0$ and $\kappa=m/\varepsilon_n$ this is the free slice action of
\eqref{eq:slice}. With the notation \eqref{eq:sr} put, for $r\ge1$,
$$
S^{(r)}(u,v)=\frac{\kappa}{2s_r}\big[C_r\,(u^2+v^2)-2uv\big];
$$
this is the classical action of $r$ slices, of Mehler type with angle
$r\theta$, and for $\theta=0$ it equals $\kappa(v-u)^2/(2r)$.

%% REV: the bijectivity of \sin_p is quoted from [HK2].
\begin{example}\label{ex:HKosc}
The slice action \eqref{eq:slice} of \cite{HK1} with $V(z)=gz^2/2$ on all of
$\Qp$ is of the form \eqref{eq:mehler} with $\kappa=m/\varepsilon_n+g/4$ and
$\kappa C=m/\varepsilon_n-g/4$. With $u_0=g\varepsilon_n/(4m)$ one has
$\sinp^2(\theta/2)=u_0/(1+u_0)$, which has a solution $\theta\in\Ep$ if and
only if $\abs{u_0}<\rp^2$. Indeed, by \eqref{eq:isom} a solution satisfies
$\abs{u_0/(1+u_0)}=\abs{\theta/2}^2<\rp^2$, hence $\abs{u_0}<\rp^2$.
Conversely, if $\abs{u_0}<\rp^2$, then $u_0/(1+u_0)$ has a square root
$y\in\Cp$ with $\abs y^2=\abs{u_0}<\rp^2$, and since $\sinp$ is a bijection of
$\Ep$ onto itself \cite[Lemma~5.2(1)]{HK2}, there is $\theta\in\Ep$ with
$\sinp(\theta/2)=y$. The Mehler slices of \cite[Section~5]{HK2} are of the
form \eqref{eq:mehler} as well.
\end{example}

\begin{lemma}\label{lem:telescope}
For $r\ge1$,
$$
\begin{aligned}
S^{(r)}(x,w)+S(w,v)&=S^{(r+1)}(x,v)+\frac{\kappa}{2}\,\frac{s_{r+1}}{s_r}\,
\big(w-d_r(v)\big)^2,\\
d_r(v)&=\frac{x+s_rv}{s_{r+1}} .
\end{aligned}
$$
\end{lemma}

\begin{proof}
The coefficient of $w^2$ on the left is
$\frac\kappa2(C_r+Cs_r)/s_r=\frac\kappa2s_{r+1}/s_r$, and the terms linear in
$w$ are $-\kappa w(x+s_rv)/s_r$. The remaining identities
$C_rs_{r+1}-1=C_{r+1}s_r$ and $Cs_{r+1}-s_r=C_{r+1}$ follow from \eqref{eq:sr}:
the second is $C_{r+1}=Cs_{r+1}-s_r$, and the first is equivalent to the
Cassini identity $s_r^2-s_{r-1}s_{r+1}=1$, which is proved by induction from
the recursion $s_{r+1}=2Cs_r-s_{r-1}$ and $s_0=0$, $s_1=1$.

Equivalently, multiplying the identity by $2s_rs_{r+1}/\kappa$, the lemma is
the polynomial identity
\begin{equation}\label{eq:telescope}
\begin{split}
&s_{r+1}\big(C_r(x^2+w^2)-2xw\big)+s_rs_{r+1}\big(C(w^2+v^2)-2wv\big)\\
&\qquad= s_r\big(C_{r+1}(x^2+v^2)-2xv\big)+\big(s_{r+1}w-x-s_rv\big)^2,
\end{split}
\end{equation}
which is checked by expanding and using $s_{r+1}=Cs_r+C_r$,
$C_{r+1}=Cs_{r+1}-s_r$ and the Cassini identity. Equation~\eqref{eq:telescope}
contains the whole content of the lemma and avoids the divisions by $s_r$ and
$s_{r+1}$.
\end{proof}

For $\theta=0$ the centre $d_r(v)=(x+rv)/(r+1)$ is the centre
\eqref{eq:centre} of \cite{HK1}, and the lemma is the completion of the
square in \cite[Eq.~(17)]{HK1}. For $\theta\ne0$ the centres are the
stationary nodes of the variational decimation of \cite[Section~5]{HK2}.

\begin{definition}\label{def:innov}
The \emph{conditional scheme} with kernel $\nu\in\K$ and width
$\sigma\in\Cp$ is Definition~\ref{def:prop} with the slice action
\eqref{eq:mehler}, the centres $d_r$ of Lemma~\ref{lem:telescope} and the
widths $w_r=s_r\sigma$. Its propagator is denoted by
$U^{(K)}_{\nu,\sigma}$.
\end{definition}

\begin{lemma}\label{lem:structure}
Let $\xi_r=(s_{K-r}\,x+s_r\,y)/s_K$ be the classical chain. In the
conditional scheme,
\begin{align}
X_r&=\xi_r+s_r\,\sigma\sum_{j=r}^{K-1}\eta_j\qquad(1\le r\le K-1),
\label{eq:dev}\\
\sum_{i=0}^{K-1}S(X_i,X_{i+1})&=S^{(K)}(x,y)+\frac{\kappa\sigma^2}{2}
\sum_{r=1}^{K-1}s_rs_{r+1}\,\eta_r^2 .\label{eq:action}
\end{align}
\end{lemma}

\begin{proof}
The chain satisfies $\xi_r=d_r(\xi_{r+1})$, by
$s_K+s_rs_{K-r-1}=s_{r+1}s_{K-r}$. Hence $u_r:=X_r-\xi_r$ satisfies
$u_r/s_r=u_{r+1}/s_{r+1}+\sigma\eta_r$ with $u_K=0$, which is
\eqref{eq:dev}. Applying Lemma~\ref{lem:telescope} for $r=1,\dots,K-1$ with
$w=X_r$, $v=X_{r+1}$ and $X_r-d_r(X_{r+1})=s_r\sigma\eta_r$ gives
\eqref{eq:action}.
\end{proof}

\begin{remark}\label{rem:width}
By \eqref{eq:dev} the rescaled deviations $(X_r-\xi_r)/s_r$ have stationary
independent increments $\sigma\eta_r$; this characterizes the widths
$w_r=s_r\sigma$ up to the constant $\sigma$. By
Proposition~\ref{prop:caustic} the fluctuation action in \eqref{eq:action}
satisfies $\abs{\frac{\kappa\sigma^2}{2}s_rs_{r+1}\eta_r^2}\le
\abs{\kappa\sigma^2}$ for every $r$ and $K$, so that a single condition on
$\sigma$ keeps it in the domain of the character at all partition levels. For
a constant width the pivot $s_{r+1}/s_r$ would appear instead, whose norm
$\abs{(r+1)/r}$ is unbounded.
\end{remark}

\subsection{The exactness theorem}

By \eqref{eq:action} the total action is the classical action plus a sum of
squares in the independent variables $\eta_r$. The amplitude therefore
factorizes, and the fluctuations enter only through the even moments of the
kernel.

\begin{theorem}\label{thm:select}
Let $\nu\in\K$, $K\ge1$, and assume
\begin{equation}\label{eq:A}
\abs{a\,S^{(K)}(x,y)}<\rp,\qquad \abs{a\kappa\sigma^2}<\rp .
\end{equation}
Then
\begin{equation}\label{eq:factor}
U^{(K)}_{\nu,\sigma}(y,x)=e_p\big(a\,S^{(K)}(x,y)\big)\prod_{r=1}^{K-1}
\Phi_\nu\Big(\frac{a\kappa\sigma^2}{2}\,s_rs_{r+1}\Big),
\end{equation}
where
\begin{equation}\label{eq:Phi}
\Phi_\nu(t)=\int_{\Zp}e_p(t\eta^2)\,\dd\nu(\eta)
=\sum_{k\ge0}\frac{m_{2k}(\nu)}{k!}\,t^k .
\end{equation}
Moreover the following are equivalent:
\begin{enumerate}
\item $U^{(K)}_{\nu,\sigma}(y,x)=e_p\big(a\,S^{(K)}(x,y)\big)$ for all $K$
and all parameters satisfying \eqref{eq:A};
\item $\Phi_\nu\equiv1$ on $\Ep$;
\item $m_{2k}(\nu)=0$ for all $k\ge1$;
\item $\frac12(\nu+\iota_*\nu)=\delta_0$.
\end{enumerate}
\end{theorem}

\begin{proof}
By \eqref{eq:action} and \eqref{eq:A} every term of $a$ times the total
action, written in the form \eqref{eq:action}, lies in $\Ep$, so $e_p$
factorizes over these terms and the integral over $\Zp^{K-1}$ factorizes over
the variables. For the equivalences,
(1) is required for all parameters, so we may take $K=2$, $\theta=0$ and
$x=y=0$ (then $s_1=1$, $s_2=2C=2$, and the product in \eqref{eq:factor}
reduces to the single factor $\Phi_\nu(a\kappa\sigma^2)$) and let
$\kappa\sigma^2$ range over $\Cp$; with \eqref{eq:A} this gives
$\Phi_\nu\equiv1$ on $\Ep$;
(2) and (3) are equivalent by the power series; (3) says that the even part
of $\nu$ has the moments of $\delta_0$, and a bounded measure is determined
by its moments.
\end{proof}

\begin{corollary}\label{cor:loc}
In the Bernoulli family, condition \textup{(1)} of
Theorem~\ref{thm:select} holds if and only if $c\in\{0,\frac12\}$. For the
fermionic kernel,
$$
U^{(K)}_{\muf,\sigma}(y,x)=e_p\big(a\,S^{(K)}(x,y)\big)
$$
for every $K$ and every $\sigma$ with $\abs{a\kappa\sigma^2}<\rp$. In
particular, for the free particle
$U^{(p^M)}_{\muf,\sigma}(y,x)=e_p\big(am(y-x)^2/(2p^N)\big)$ for all $M$,
which is \cite[Eq.~(17)]{HK1}, and for the oscillator the amplitude is the
character of the Mehler action of angle $K\theta$.
\end{corollary}

\begin{proof}
Proposition~\ref{prop:select}(2) and Corollary~\ref{cor:fermi}(4).
\end{proof}

%% REV: new remark. The set of all exact kernels.
\begin{remark}[Exact kernels]\label{rem:exact}
Condition (4) of Theorem~\ref{thm:select} describes all kernels with
classical quadratic amplitudes: they are the measures $\nu=\delta_0+\lambda$
with $\lambda$ a bounded measure of norm at most one that is odd,
$\iota_*\lambda=-\lambda$. Every such measure is a fluctuation kernel, since
an odd measure has total mass zero. An example with three atoms is
$\delta_0+\frac12(\delta_1-\delta_{-1})$, with Amice transform
$1+\frac12\big[(1+T)-(1+T)^{-1}\big]$. The exact kernels are not closed under
convolution: for $\muf*\muf$ one has $m_2=\frac12$ by
Remark~\ref{rem:linear}. Within this set the fermionic measure is
distinguished as the solution of $(\tau+1)\nu=2\delta_0$, that is, as the
convolution inverse of the fair coin, and by Proposition~\ref{prop:select}
it is the only non-atomic exact kernel in the Bernoulli family.
\end{remark}

\begin{remark}\label{rem:compare}
Corollary~\ref{cor:loc} is the $p$-adic form of the exactness of the
semiclassical approximation for quadratic actions. Over $\R$ the $r$-th
Gaussian integral produces the pivot $(s_{r+1}/s_r)^{-1/2}$, and the product
of the pivots is the Van Vleck prefactor $s_K^{-1/2}$. Here the paths
genuinely fluctuate, as \eqref{eq:dev} and Corollary~\ref{cor:binomial} show,
but each mode integrates to $1$: the fluctuation action is even in $\eta_r$,
and by \textup{(R$0$)} the fermionic kernel integrates an even function by
its value at the classical point. The amplitude is independent of the
fluctuation scale $\sigma$. The mechanism, a measure which under an involution
concentrates on the fixed point, is the one at work in the exact
stationary-phase formulas of Duistermaat--Heckman type \cite{DH,Witten}.
\end{remark}

\subsection{General kernels and the law of the paths}

For a kernel whose even part differs from $\delta_0$ the factors $\Phi_\nu$
in \eqref{eq:factor} are non-trivial at finite $K$. We show that for the free
particle they disappear under refinement at rate $p^{-M}$, and we determine
the law of the fluctuating path itself.

\begin{proposition}\label{prop:generalnu}
Consider the free particle, $\theta=0$, $\kappa=m/\varepsilon_{N-M}$,
$K=p^M$, with $\abs{am}p^N\max\{\abs{y-x}^2,\abs\sigma^2\}<\rp$. Then for
every $\nu\in\K$ and $M\ge0$,
$$
\Big\lvert U^{(p^M)}_{\nu,\sigma}(y,x)-e_p\Big(\frac{am(y-x)^2}{2p^N}\Big)
\Big\rvert_p\le\abs{am\sigma^2}\,p^{N-M}.
$$
\end{proposition}

\begin{proof}
Here $\abs{a\kappa\sigma^2}=\abs{am\sigma^2}p^{N-M}$, and
$\abs{\Phi_\nu(t)-1}\le\abs t$ on $\Ep$ by \eqref{eq:isom}. The claim follows
from \eqref{eq:factor} and Proposition~\ref{prop:caustic}.
\end{proof}

\begin{corollary}\label{cor:binomial}
In the conditional scheme with $K=p^M$, for fixed $r\ge1$ the law of the
normalized deviation $(X_r-\xi_r)/(s_r\sigma)$ is $\nu^{*(p^M-r)}$, and it
converges weakly to $\nu^{*(-r)}$ as $M\to\infty$. For $\nu=\muf$ the limit is
the binomial law $2^{-r}\sum_{k=0}^r\binom rk\delta_k$.
\end{corollary}

\begin{proof}
Equation \eqref{eq:dev}, Corollary~\ref{cor:div}(2) and
Proposition~\ref{prop:family}(5).
\end{proof}

%% REV: new corollary. Nodes of a fixed coarse partition.
\begin{corollary}\label{cor:coarse}
Let $m\ge1$, $1\le j<p^m$, $M\ge m$, and consider the node $r=jp^{M-m}$ of the
conditional scheme with $K=p^M$.
\begin{enumerate}
\item For all $\eta\in\Zp^{K-1}$,
$\abs{X_r-\xi_r}\le\abs\sigma\,\abs j\,p^{m-M}$.
\item The normalized deviation $(X_r-\xi_r)/(s_r\sigma)$ has law
$\rho^{*p^{M-m}}$ with $\rho=\nu^{*(p^m-j)}\in\K$, and for every continuous
$f=\sum_ka_k\binom\eta k$ on $\Zp$ its mean value differs from $f(0)$ by at
most $\sup_{k\ge1}\abs{a_k}\min\{1,k\,p^{m-M}\}$.
\end{enumerate}
\end{corollary}

\begin{proof}
(1) follows from \eqref{eq:dev} and $\abs{s_r}=\abs r$
(Proposition~\ref{prop:caustic}). (2) By \eqref{eq:dev} the normalized
deviation is a sum of $K-r=(p^m-j)p^{M-m}$ independent variables with law
$\nu$; apply Lemma~\ref{lem:group}(2) and Theorem~\ref{thm:lln} to $\rho$,
with $M-m$ in place of $M$.
\end{proof}

%% REV: the closing paragraph of this section.
The two corollaries describe two regimes. For the free particle the node
$r=jp^{M-m}$ sits at the fixed fraction $j/p^m$ of the segment,
$\xi_r=x+\frac j{p^m}(y-x)$ for all $M\ge m$: at the nodes of a fixed coarse
partition the path returns to the classical chain under refinement, and even
its normalized deviation collapses onto the classical point. This is the law
of large numbers of Theorem~\ref{thm:lln} at work. At a fixed number $r$ of
steps from the initial point the normalized deviation keeps the limit law
$\nu^{*(-r)}$, and for the fermionic kernel this is the law of $r$ steps of a
fair random walk: the inverse of a coin generates, through its convolution
powers, an ordinary positive probability law for the position at each node.

\section{Nodal coordinates: the fluctuation prefactor}\label{sec:node}

By Remark~\ref{rem:linear} the coordinates in which the fluctuations are
independent are part of the model. In Section~\ref{sec:quad} these were the
conditional displacements; here they are the displacements at the nodes
themselves. The modes are then coupled by nearest-neighbour bonds, and the
fluctuations produce a prefactor that does not depend on the endpoints.

\subsection{The nodal scheme}

Let $S$ be the slice action \eqref{eq:mehler} and $\xi_r$ the classical
chain of Lemma~\ref{lem:structure}, and let
$X_r=\xi_r+\sigma\eta_r$ for $1\le r\le K-1$, with independent $\eta_r$
distributed according to $\muf$. The classical chain is stationary,
$$
2C\xi_r=\xi_{r-1}+\xi_{r+1},
$$
and the total action is quadratic; hence
$$
\sum_{i=0}^{K-1}S(X_i,X_{i+1})=S^{(K)}(x,y)+\kappa\sigma^2
\Big[C\sum_{r=1}^{K-1}\eta_r^2-\sum_{r=1}^{K-2}\eta_r\eta_{r+1}\Big].
$$
%% REV: the hypothesis on \beta is stated as an assumption.
Put $\beta:=a\kappa\sigma^2$ and assume $\abs\beta<\rp$ and
$\abs{aS^{(K)}(x,y)}<\rp$. The amplitude equals
$e_p(aS^{(K)}(x,y))\,Z^{(K)}$, where
\begin{equation}\label{eq:ZK}
Z^{(K)}=Z^{(K)}(\beta,C):=\int_{\Zp^{K-1}}
e_p\Big(\beta\Big[C\sum_{r=1}^{K-1}\eta_r^2-\sum_{r=1}^{K-2}\eta_r\eta_{r+1}\Big]\Big)
\prod_{r=1}^{K-1}\dd\muf(\eta_r)
\end{equation}
does not depend on $x$, $y$; in particular $Z^{(1)}=1$. Put
$\gamma_\beta:=\abs\beta/\rp<1$, and for odd $j$ let
$$
J_j:=\int_{\Zp}\eta^j\,e_p(\beta C\eta^2)\,\dd\muf(\eta)
=\sum_{k\ge0}\frac{(\beta C)^k}{k!}\,E_{2k+j}(0),\qquad\abs{J_j}\le1 .
$$

The integral \eqref{eq:ZK} is the partition function of a one-dimensional
chain with site weight $e_p(\beta C\eta^2)\,\dd\muf(\eta)$ and bond weight
$e_p(-\beta\eta_r\eta_{r+1})$. Expanding the bonds and applying
\textup{(R$0$)} at each site turns it into a sum over tilings, that is, a
polymer expansion.

\begin{theorem}\label{thm:polymer}
For $k\ge0$ let
$$
G_{2k+1}:=\sum_{n_1,\dots,n_{2k+1}}\ \prod_{i=1}^{2k+1}\frac{(-\beta)^{n_i}}{n_i!}
\ \prod_{i=0}^{2k+1}J_{n_i+n_{i+1}},\qquad n_0=n_{2k+2}:=0,
$$
the sum being over $n_i\ge1$ with $n_i$ odd for odd $i$ and even for even
$i$; the lowest order term comes from the smallest admissible values, namely
$n_i=1$ for odd $i$ and $n_i=2$ for even $i$. Then
\begin{equation}\label{eq:genfn}
\sum_{K\ge1}Z^{(K)}u^{K-1}=\frac{1}{\Delta(u)},\qquad
\Delta(u)=1-u-\sum_{k\ge0}G_{2k+1}\,u^{2k+2},
\end{equation}
with
$$
\abs{G_{2k+1}}\le\abs\beta^{2k+1}\gamma_\beta^{\,k},
$$
and, as formal power series in $\beta$ (see Remark~\ref{rem:formal}),
\begin{equation}\label{eq:Gexp}
G_1=-\frac\beta4+\frac{C\beta^2}{4}-\frac{(30C^2+1)\beta^3}{96}+O(\beta^4),
\qquad G_3=\frac{\beta^4}{128}+O(\beta^5).
\end{equation}
In particular
$\abs{Z^{(K)}-1+(K-2)\beta/4}\le\abs\beta\,\gamma_\beta$ for $K\ge2$.
\end{theorem}

\begin{proof}
Expand each bond factor
$e_p(-\beta\eta_r\eta_{r+1})=\sum_{n\ge0}(-\beta)^n\eta_r^n\eta_{r+1}^n/n!$;
the multiple series converges uniformly and may be integrated term by term.
A term with bond exponents $(n_1,\dots,n_{K-2})$ factorizes over the sites,
and the site $r$ contributes
$\int\eta^{\,n_{r-1}+n_r}e_p(\beta C\eta^2)\,\dd\muf$. By \textup{(R$0$)}
this is $1$ if $n_{r-1}+n_r=0$, it is $0$ if $n_{r-1}+n_r$ is even and
positive, and it is $J_{n_{r-1}+n_r}$ otherwise. Hence the non-zero terms are
those in which every maximal run of consecutive bonds with $n_i\ge1$ starts
and ends with an odd exponent and alternates in parity. Such a run has an odd
number $2k+1$ of bonds, covers $2k+2$ sites, and its total weight is
$G_{2k+1}$; sites outside the runs carry weight $1$. Therefore $Z^{(K)}$ is
the sum over tilings of $K-1$ sites by monomers of weight $1$ and blocks of
$2k+2$ sites of weight $G_{2k+1}$, which is \eqref{eq:genfn}. The bound for
$G_{2k+1}$ follows from
$\abs{\beta^n/n!}\le\abs\beta\gamma_\beta^{\,n-1}$ and $\abs{J_j}\le1$: a
term with exponents $(n_1,\dots,n_{2k+1})$ has norm at most
$\abs\beta^{2k+1}\gamma_\beta^{\,\sum_in_i-(2k+1)}$, and
$\sum_in_i\ge(k+1)+2k=3k+1$ for admissible exponents. The expansions follow
from $E_1(0)=-\frac12$, $E_3(0)=\frac14$,
$E_5(0)=-\frac12$, and the last statement from
$Z^{(K)}=1+(K-2)G_1+\cdots$, where the omitted terms and
$G_1+\beta/4$ have norm at most $\abs\beta\gamma_\beta$.
\end{proof}

The dependence of $Z^{(K)}$ on $K$ is read off from the zero of $\Delta$
near $u=1$, in the same way as the leading eigenvalue of a transfer matrix
governs a one-dimensional chain.

%% REV: Theorem 6.2. Part (1): equality at K=1. Part (2): asymptotic form
%% Z^{(K)}=\mathcal Z(K)+O(\beta^K) and uniqueness of \mathcal Z. Part (3):
%% the p-adic estimates are equalities.
\begin{theorem}\label{thm:spectral}
Let $\abs\beta<\rp$ and $g(u)=\sum_{k\ge0}G_{2k+1}u^{2k+2}$.
\begin{enumerate}
\item $\Delta$ has a unique zero $u_1$ with $\abs{u_1-1}\le\abs\beta$. Put
$\lambda_*=1/u_1$ and $Z_*=\lambda_*/(1+g'(u_1))$. Then for all $K\ge1$
$$
\big\lvert Z^{(K)}-Z_*\,\lambda_*^{K-1}\big\rvert_p\le\abs\beta^{K},
$$
with equality for $K=1$.
\item The function $\mathcal Z(k)=Z_*\lambda_*^{-1}e_p(k\logp\lambda_*)$ is
analytic on $\Zp$, and
$$
Z^{(K)}=\mathcal Z(K)+O(\beta^K),\qquad\text{that is,}\qquad
\big\lvert Z^{(K)}-\mathcal Z(K)\big\rvert_p\le\abs\beta^K\quad(K\ge1).
$$
It is the only continuous function on $\Zp$ with
$Z^{(K)}-\mathcal Z(K)\to0$ as $K\to\infty$. Along $K=p^M$,
$$
\big\lvert Z^{(p^M)}-\mathcal Z(0)\big\rvert_p\le\abs\beta\,p^{-M},\qquad
\mathcal Z(0)=\frac{1}{1+g'(u_1)} .
$$
\item As formal power series in $\beta$ (see Remark~\ref{rem:formal}),
$$
\lambda_*=1-\frac\beta4+\Big(\frac C4-\frac1{16}\Big)\beta^2+O(\beta^3),\qquad
\mathcal Z(0)=1+\frac\beta2+\Big(\frac38-\frac C2\Big)\beta^2+O(\beta^3).
$$
The corresponding $p$-adic estimates are
$\abs{\lambda_*-1}=\abs{\mathcal Z(0)-1}=\abs\beta$.
\end{enumerate}
\end{theorem}

\begin{proof}
(1) On the disc $\abs{u-1}\le\abs\beta$, which lies in the unit disc, one
has $\abs{g(u)-g(u')}\le\abs\beta\,\abs{u-u'}$: by
Theorem~\ref{thm:polymer} $\abs{G_{2k+1}}\le\abs\beta^{2k+1}\gamma_\beta^{\,k}
\le\abs\beta$, and $\abs{u^j-u'^j}\le\abs{u-u'}$ for $\abs u,\abs{u'}\le1$.
Hence $u\mapsto1-g(u)$ is a contraction with constant $\abs\beta$, and its
fixed point $u_1$ is the zero of $\Delta$ in the disc. Write
$\Delta(u)=\sum_j\Delta_ju^j$, so that
$\abs{\Delta_j}\le\abs\beta^{j-1}$ for $j\ge1$, and
$\Delta(u)=(1-\lambda_*u)H(u)$ with $H=\sum_kh_ku^k$. Since
$\Delta(u_1)=0$, one finds
$h_k=-\lambda_*^k\sum_{j>k}\Delta_ju_1^j$, so $\abs{h_k}\le\abs\beta^k$ and
$1/H=\sum_kc_ku^k$ with $\abs{c_k}\le\abs\beta^k$. Then
$Z^{(K)}=\sum_{k=0}^{K-1}c_k\lambda_*^{K-1-k}
=\lambda_*^{K-1}\big[H(u_1)^{-1}-\sum_{k\ge K}c_ku_1^k\big]$, and
$H(u_1)=-u_1\Delta'(u_1)=u_1(1+g'(u_1))$. For the case $K=1$, recall that
$\abs{G_1+\beta/4}\le\abs\beta\gamma_\beta$ and
$\abs{G_{2k+1}}\le\abs\beta^3$ for $k\ge1$. Hence, modulo elements of norm
less than $\abs\beta$, one has $g(u_1)\equiv-\beta/4$ and
$g'(u_1)\equiv-\beta/2$, so that $\lambda_*\equiv1-\beta/4$,
$Z_*\equiv1+\beta/4$ and $\mathcal Z(0)\equiv1+\beta/2$. Since
$Z^{(1)}=1$, this gives $\abs{Z^{(1)}-Z_*}=\abs\beta$, and it gives the
equalities in (3).

(2) Since $\abs{\lambda_*-1}=\abs\beta<\rp$, the function
$\lambda_*^k=e_p(k\logp\lambda_*)$ is analytic in $k$, and
$\mathcal Z(K)=Z_*\lambda_*^{K-1}$ for $K\in\N$, so the first statement is
(1). If $\mathcal Z'$ is continuous on $\Zp$ and
$Z^{(K)}-\mathcal Z'(K)\to0$ as $K\to\infty$, then
$\mathcal Z'(K)-\mathcal Z(K)\to0$ as $K\to\infty$; every $k\in\Zp$ is the
$p$-adic limit of a sequence of positive integers tending to infinity, and
continuity gives $\mathcal Z'(k)=\mathcal Z(k)$. Finally
$\abs{\lambda_*^{p^M}-1}=p^{-M}\abs\beta$,
$\abs\beta^{p^M}\le\abs\beta p^{-M}$, and
$\mathcal Z(0)=Z_*/\lambda_*$.

(3) The expansions follow from $u_1=1-g(u_1)$ and the expansion of $G_1$.
\end{proof}

%% REV: this paragraph is new.
Thus the prefactor is not an arbitrary sequence in $K$: up to a correction
that is exponentially small in the number of slices it is the analytic
function $\mathcal Z(K)=Z_*\lambda_*^{K-1}$, and $\mathcal Z$ is determined
by the sequence. At $K=1$, where no node fluctuates, the correction has its
full size $\abs\beta$.

\begin{remark}[Formal expansions]\label{rem:formal}
The symbols $O(\beta^j)$ in \eqref{eq:Gexp} and in
Theorem~\ref{thm:spectral}(3) refer to the order in $\beta$: the displayed
equalities are identities of formal power series, and the coefficients of the
higher powers need not be $p$-adic integers. For instance the coefficient of
$\beta^4$ in $G_1$ equals $\frac{25}{48}$ when $C=1$, and
$v_3\bigl(\frac{25}{48}\bigr)=-1$; consequently, at $\beta=3$, the remainder
of the truncated expansion of $G_1$ has norm $\abs\beta^3$ and not
$\abs\beta^4$. The $p$-adic estimates proved in this paper are the bounds
$\abs{G_{2k+1}}\le\abs\beta^{2k+1}\gamma_\beta^{\,k}$, the inequalities of
Theorem~\ref{thm:spectral}, and the bounds
$\norm{V_\nu-V}\le\abs\sigma\norm V$ and $\norm{R_3}\le\abs\sigma^3\norm V$ of
Theorem~\ref{thm:rigid}(4); these hold uniformly in the partition and in the
kernel.
\end{remark}

\begin{remark}\label{rem:schemes}
\emph{The vacuum factor.} To leading order
$\lambda_*=e_p(-\beta/4)$ is the mean-field value of the bond weight
$e_p(-\beta\eta_r\eta_{r+1})$ at $\eta=m_1(\muf)=-\frac12$; it originates in
the reflection centre of \textup{(R$\tfrac12$)}. The factor
$\lambda_*^{K-1}$ is extensive in the number of slices, and
$-a^{-1}\logp\lambda_*$ is an energy per slice. It corresponds to the
normalization constant $(m/2\pi i\hbar\varepsilon)^{1/2}$ attached to each
slice of the real path integral, which over $\R$ must be supplied by hand. In
the refinement limit no subtraction is needed, because $\lambda_*^{p^M}\to1$:
an extensive quantity vanishes as the number of slices tends to zero
$p$-adically.

\emph{Two regimes.} For the free particle at fixed width $\sigma$ the coupling
$\beta_M=am\sigma^2/\varepsilon_{N-M}$ satisfies
$\abs{\beta_M}=\abs{am\sigma^2}p^{N-M}\to0$, and
$\abs{Z^{(p^M)}(\beta_M)-1}\le\abs{\beta_M}$: the nodal and the conditional
schemes have the same continuum limit, the classical amplitude
\eqref{eq:introfree}. At fixed coupling $\beta$, that is, for the diffusive
scaling $\sigma^2=\beta\varepsilon/(am)$ which over $\R$ corresponds to
$\langle(\Delta x)^2\rangle=\hbar\varepsilon/m$, the limit is
$e_p\big(am(y-x)^2/(2p^N)\big)\,\mathcal Z(0)$ with the position-independent
factor $\mathcal Z(0)=1+\beta/2-\beta^2/8+O(\beta^3)$. This is the
counterpart, in the nodal scheme, of the position-independent prefactor
$(m/2\pi i\hbar T)^{1/2}$ of the real free particle.
\end{remark}

\begin{remark}\label{rem:nodegeneral}
For an arbitrary kernel $\nu$ in the nodal scheme, expanding the character to
first order gives
$\abs{Z^{(K)}_\nu-1-\beta[(K-1)C\,m_2-(K-2)m_1^2]}\le\abs\beta\gamma_\beta$.
The first-order prefactor is thus governed by the first two moments, and
along $K=p^M$ it tends to $1-\beta(C\,m_2-2m_1^2)$.
\end{remark}

\section{Potentials: universality and the renormalized
potential}\label{sec:int}

For the free particle the fluctuations of every kernel disappear from the
continuum amplitude (Proposition~\ref{prop:generalnu}). In the presence of a
potential they leave a lasting effect, which this section determines: the
potential is replaced by a renormalized potential $V_\nu$, and the continuum
amplitude is the tree-level perfect amplitude of \cite{HK2} for $V_\nu$.

\subsection{Setting}

%% REV: the centres are identified with the kinematic decimation of [HK2];
%% the sentence after (7.1) refers to the completed-square form of the action.
We return to the slice action \eqref{eq:slice} of \cite{HK1} with
$m\in\Qp^\times$ and a potential $V\in\T$, regarded as a function on $\Qp$
that vanishes outside $\Zp$, as in \cite[Section~4]{HK2}. Let $x,y\in\Zp$,
$\sigma\in\Zp$, $\nu\in\K$, and assume
\begin{equation}\label{eq:dom}
\abs a\,\max\{\abs m\,p^N,\ \norm V\}<\rp .
\end{equation}
We use the conditional scheme with $\theta=0$,
$K=p^M$, $\kappa=m/\varepsilon_{N-M}$: the centres are the conditional
stationary points \eqref{eq:centre} of the free action, as in \cite{HK1},
which is the kinematic decimation of \cite[Section~4]{HK2}. Then
$X_r=\xi_r+r\sigma\sum_{j\ge r}\eta_j$ with $\xi_r=x+r(y-x)/p^M$, and we
denote the propagator by $U^{(M)}_{\nu,\sigma}[V](y,x)$. By \eqref{eq:action}
the total action is the free classical action $m(y-x)^2/(2p^N)$, plus the
fluctuation action $\frac{\kappa\sigma^2}2\sum_rr(r+1)\eta_r^2$, minus the sum
of the values of $V$ at the midpoints. The single condition \eqref{eq:dom}
places each of these terms, multiplied by $a$, in $\Ep$ at every partition
level: the first has norm at most $\abs{am}p^N$, each fluctuation term has
norm at most $\abs{a\kappa\sigma^2}=\abs{am\sigma^2}p^{N-M}$, and each
potential term has norm at most $\abs a\norm V$. By \eqref{eq:dev} the
midpoints are
\begin{equation}\label{eq:mid}
\begin{aligned}
P_i:=\frac{X_i+X_{i+1}}{2}&=P_i^0+\frac\sigma2\Big[i\,\eta_i+(2i+1)\sum_{j>i}\eta_j\Big],\\
P_i^0&=x+\frac{(2i+1)(y-x)}{2p^M},
\end{aligned}
\end{equation}
where the term $i\,\eta_i$ is absent for $i=0$. Since the displacement lies in
$\Zp$, $P_i\in\Zp$ if and only if $P_i^0\in\Zp$.

Since $V$ vanishes outside $\Zp$, a slice contributes to the interaction
only if its midpoint lies in $\Zp$. The next lemma locates these slices.

\begin{lemma}\label{lem:midpoints}
Let $x\ne y$, $\ell=v_p(y-x)$, $\rho=p^{-\ell}(y-x)$ and $M\ge\ell$. Then
$P_i^0\in\Zp$ exactly for $i=i_q:=\big((2q+1)p^{M-\ell}-1\big)/2$,
$0\le q<p^\ell$, and $P^0_{i_q}=z_q:=x+\rho(q+\frac12)$. Consequently, for
$\nu=\delta_0$,
$$
\begin{aligned}
U^{(M)}_{\delta_0}[V](y,x)&=U_{\free}(y,x)\,e_p\big(-a\,W^*[V](x,y)\big),\\
W^*[V](x,y)&:=\sum_{q=0}^{p^\ell-1}V\big(x+\rho(q+\tfrac12)\big),
\end{aligned}
$$
for all $M\ge\ell$.
\end{lemma}

\begin{proof}
$v_p\big((2i+1)(y-x)/(2p^M)\big)\ge0$ means $p^{M-\ell}\mid2i+1$. Since
$p^{M-\ell}$ is odd, the odd numbers $2i+1$ divisible by $p^{M-\ell}$ are
exactly $(2q+1)p^{M-\ell}$, and $2i+1<2p^M$ gives $0\le q<p^\ell$. The second
statement is the stabilization of \cite[Proposition~4.7]{HK2}.
\end{proof}

The function $W^*[V]$ is the interaction part of the perfect action of
\cite{HK2}; we put $W^*[V](x,x):=0$.

\subsection{The continuum limit}

Each contributing midpoint $P_{i_q}$ carries its own displacement
$-\frac\sigma4\eta_{i_q}$, up to terms that vanish under refinement.
Integrating this displacement against $\nu$ dresses the Boltzmann weight
$e_p(-aV)$ as follows.

For $V$ with $\norm V<\rp/\abs a$ put $F:=e_p(-aV)$ and define the
\emph{dressed Boltzmann weight}
\begin{equation}\label{eq:dress}
F_\nu:=\Theta^{\sigma/4}_\nu\,F,\quad\text{that is,}\quad
F_\nu(z)=\int_{\Zp}e_p\big(-aV(z-\tfrac\sigma4\eta)\big)\,\dd\nu(\eta),
\end{equation}
and set
$V_\nu:=-\frac1a\logp F_\nu$.

\begin{theorem}\label{thm:offdiag}
Assume \eqref{eq:dom}, let $x\ne y$ in $\Zp$, $\ell=v_p(y-x)$, and $M>\ell$.
Then
$$
\begin{aligned}
&\Big\lvert U^{(M)}_{\nu,\sigma}[V](y,x)-U_{\free}(y,x)\prod_{q=0}^{p^\ell-1}F_\nu(z_q)\Big\rvert_p\\
&\qquad\le\max\big\{\abs{am\sigma^2}\,p^{N-M},\
\abs a\norm V\abs\sigma\,p^{\ell-M}\big\}.
\end{aligned}
$$
Hence the limit $U^\infty_{\nu,\sigma}[V](y,x):=\lim_{M\to\infty}
U^{(M)}_{\nu,\sigma}[V](y,x)$ exists and
\begin{equation}\label{eq:limit}
U^\infty_{\nu,\sigma}[V](y,x)=U_{\free}(y,x)\,
e_p\big(-a\,W^*[V_\nu](x,y)\big).
\end{equation}
\end{theorem}

%% REV: the proof states where M>\ell is used.
\begin{proof}
By \eqref{eq:action} with $\theta=0$ and Lemma~\ref{lem:midpoints}, the
integrand of $U^{(M)}_{\nu,\sigma}[V]$ is
$$
U_{\free}(y,x)\prod_{r=1}^{p^M-1}e_p\Big(\frac{a\kappa\sigma^2}{2}r(r+1)\eta_r^2\Big)
\prod_{q=0}^{p^\ell-1}e_p\big(-aV(P_{i_q})\big).
$$
All factors have norm $1$. Each factor of the first product differs from $1$
by at most $\abs{a\kappa\sigma^2}=\abs{am\sigma^2}p^{N-M}$. Since $M>\ell$,
one has $1\le i_q\le p^M-1$, so that each contributing midpoint has its own
variable $\eta_{i_q}$, and by \eqref{eq:mid}
$$
P_{i_q}-\big(z_q-\tfrac\sigma4\eta_{i_q}\big)
=\frac\sigma4(2i_q+1)\Big(\eta_{i_q}+2\sum_{j>i_q}\eta_j\Big).
$$
Here $\abs{2i_q+1}=\abs{2q+1}\,p^{\ell-M}\le p^{\ell-M}$, hence
$\big\lvert P_{i_q}-\big(z_q-\tfrac\sigma4\eta_{i_q}\big)\big\rvert_p
\le\abs\sigma\,p^{\ell-M}$.
By the Lipschitz property and \eqref{eq:isom}, each factor of the second
product therefore differs from $e_p(-aV(z_q-\frac\sigma4\eta_{i_q}))$ by at
most $\abs a\norm V\abs\sigma p^{\ell-M}$. After these replacements the
integrand is a product of functions of the distinct variables $\eta_{i_q}$,
and its integral is $U_{\free}\prod_qF_\nu(z_q)$. Since
the product kernel has norm $1$, the error of the integral is at most the
error of the integrand. Finally $\prod_qF_\nu(z_q)=e_p(-a\sum_qV_\nu(z_q))$.
\end{proof}

%% REV: this paragraph is new.
The estimate of the midpoints is the heart of the matter. At finite $M$ the
midpoint $P_{i_q}$ depends on all the later increments $\eta_j$, $j>i_q$, so
that the contributing midpoints are strongly correlated. Their common part
carries the factor $2i_q+1$, which is divisible by $p^{M-\ell}$, and it
disappears under refinement; what remains at each midpoint is one
independent displacement of width $\sigma/4$. The number $p^\ell$ of
contributing midpoints is fixed by the distance of the endpoints, and the
continuum limit contains exactly one fluctuation integral for each of them.

\subsection{Universality}

Theorem~\ref{thm:offdiag} expresses the continuum amplitude through the
single map $V\mapsto V_\nu$. We now study this map: it is an isometric action
of the group $\K$, and it identifies the continuum theory of every kernel
with the tree-level theory of \cite{HK2}.

Let $\mathcal B_a:=\{V\in\T:\norm V<\rp/\abs a\}$.

\begin{theorem}\label{thm:rigid}
For $\nu\in\K$ and $\sigma\in\Zp$ let $D_{\nu,\sigma}V:=V_\nu$ as in
\eqref{eq:dress}.
\begin{enumerate}
\item $D_{\nu,\sigma}$ is a bijection of $\mathcal B_a$ with
$\norm{D_{\nu,\sigma}V-D_{\nu,\sigma}V'}=\norm{V-V'}$, and
$$
D_{\nu,\sigma}D_{\nu',\sigma}=D_{\nu*\nu',\sigma},\qquad
D_{\delta_0,\sigma}=D_{\nu,0}=\mathrm{id}.
$$
Thus $\nu\mapsto D_{\nu,\sigma}$ is an action of the group $\K$ on
$\mathcal B_a$ by isometries. Every constant potential is fixed by this
action.
\item Under \eqref{eq:dom}, for all $x\ne y$ in $\Zp$,
$$
U^\infty_{\nu,\sigma}[V](y,x)=U^\infty_{\delta_0}[V_\nu](y,x)
=U_{\free}(y,x)\,e_p\big(-a\,W^*[V_\nu](x,y)\big):
$$
the continuum amplitude of the kernel $\nu$ with potential $V$ is the
tree-level perfect amplitude of \cite{HK2} with potential $V_\nu$.
\item For $z\in\Zp$,
$$
U^\infty_{\nu,\sigma}[V]\big(z+\tfrac12,\,z-\tfrac12\big)
=e_p\Big(\frac{am}{2p^N}\Big)\,F_\nu(z).
$$
Hence the amplitudes at unit separation determine $F_\nu$, and the bare
potential is recovered from them by
$e_p(-aV)=\Theta^{\sigma/4}_{\nu^{*(-1)}}F_\nu$, that is,
$V=D_{\nu^{*(-1)},\sigma}V_\nu$.
\item One has $\norm{V_\nu-V}\le\abs\sigma\norm V$ and
\begin{equation}\label{eq:Vexp}
V_\nu=V-\frac\sigma4\,m_1V'+\frac{\sigma^2}{32}
\Big[m_2V''-a\,(m_2-m_1^2)\,(V')^2\Big]+R_3,\qquad
\norm{R_3}\le\abs\sigma^3\norm V,
\end{equation}
where $m_k=m_k(\nu)$.
\end{enumerate}
\end{theorem}

\begin{proof}
(1) The map $E\colon V\mapsto e_p(-aV)$ is a bijection of $\mathcal B_a$ onto
$\mathcal U:=\{G\in\T:\norm{G-1}<\rp\}$ with
$\norm{E(V)-E(V')}=\abs a\norm{V-V'}$, and its inverse is
$G\mapsto-a^{-1}\logp G$. By Lemma~\ref{lem:group}(3) the operator
$\Theta^{\sigma/4}_\nu$ is a linear isometric bijection of $\T$ fixing $1$,
hence a bijection of $\mathcal U$. Since
$D_{\nu,\sigma}=E^{-1}\Theta^{\sigma/4}_\nu E$, it is an isometric bijection
of $\mathcal B_a$, and the composition rule follows from
$\Theta^h_\nu\Theta^h_{\nu'}=\Theta^h_{\nu*\nu'}$. Constants are fixed because
$\Theta^{\sigma/4}_\nu$ is linear and fixes $1$.

(2) Since $D_{\nu,\sigma}0=0$, part (1) gives $\norm{V_\nu}=\norm V$, so
$V_\nu$ satisfies \eqref{eq:dom}. The claim follows from \eqref{eq:limit}
and Lemma~\ref{lem:midpoints} applied to $V_\nu$.

(3) For $x=z-\frac12$, $y=z+\frac12$ one has $\ell=0$, $\rho=1$ and
$z_0=z$, so Theorem~\ref{thm:offdiag} gives the formula. An element of $\T$
is determined by its values on $\Zp$, and (1) gives the inversion.

(4) Let $F=e_p(-aV)$ and $h=\sigma/4$. By \eqref{eq:Theta},
$F_\nu/F=1+w$ with $w=\sum_{k\ge1}(-h)^km_k\,\partial^{[k]}F/F$. For $k\ge1$,
$\norm{\partial^{[k]}F}=\norm{\partial^{[k]}(F-1)}\le\abs a\norm V$, and
$\norm{1/F}=1$. Regarded as a power series in $\sigma$ with coefficients in
$\T$, $w$ has no constant term and Gauss norm at most $\abs a\norm V<\rp$.
Since $\rp^{\,n-1}\le\abs n$ for all $n\ge1$, every term $w^n/n$ of
$\logp(1+w)$ has Gauss norm at most $\abs a\norm V$. Hence
$V_\nu-V=-a^{-1}\logp(1+w)$ is a power series in $\sigma$ without constant
term whose coefficients have norm at most $\norm V$, and since
$\abs\sigma\le1$ this gives both bounds.
The coefficients of $\sigma$ and $\sigma^2$ are obtained from
$F'=-aV'F$, $F''=(-aV''+a^2(V')^2)F$ and
$\logp(1+w)=w-w^2/2+\cdots$.
\end{proof}

\begin{corollary}\label{cor:nuc}
For the Bernoulli family, $c\in\OO$,
\begin{gather*}
V_{\nu_c}=V+\frac{c\,\sigma}{4}\,V'+\frac{\sigma^2}{32}\,c\,
\Big[(2c-1)\,V''+a\,(1-c)\,(V')^2\Big]+R_3,\\
e_p\big(-aV(z)\big)=(1-c)\,e_p\big(-aV_{\nu_c}(z)\big)
+c\,e_p\big(-aV_{\nu_c}(z-\tfrac\sigma4)\big).
\end{gather*}
For the fermionic kernel,
\begin{gather*}
V_{\muf}=V+\frac\sigma8\,V'+\frac{a\sigma^2}{128}\,(V')^2+R_3,\\
e_p\big(-aV(z)\big)=\tfrac12\Big[e_p\big(-aV_{\muf}(z)\big)
+e_p\big(-aV_{\muf}(z-\tfrac\sigma4)\big)\Big],\\
e_p\big(-aV_{\muf}(z)\big)=\lim_{L\to\infty}\sum_{k=0}^{p^L-1}(-1)^k\,
e_p\big(-aV(z-\tfrac\sigma4k)\big).
\end{gather*}
\end{corollary}

\begin{proof}
Insert $m_1=-c$, $m_2=c(2c-1)$, $m_2-m_1^2=-c(1-c)$ from
Proposition~\ref{prop:family}(4) into \eqref{eq:Vexp}. The second formula is
$e_p(-aV)=\Theta^{\sigma/4}_{b_c}F_{\nu_c}$, by
Theorem~\ref{thm:rigid}(3) and $\nu_c^{*(-1)}=b_c$. The last formula is
Corollary~\ref{cor:fermi}(1) applied to \eqref{eq:dress}.
\end{proof}

For the fermionic kernel the three formulas have a direct meaning. The bare
Boltzmann weight is the average of the renormalized weight over one step of a
fair coin, of length $\sigma/4$. Conversely the renormalized weight is the
alternating sum of the bare weight over the lattice
$z-\frac\sigma4\N_0$: the lattice of Maslov signs of
Section~\ref{sec:lattice}, which over $\R$ assembles the Van Vleck
determinant of the oscillator from free determinants, here assembles the
renormalized potential from the bare one. To first order the fluctuations
displace the potential by $\sigma/8$, which is the reflection centre
$-\frac12$ of \textup{(R$\tfrac12$)} in units of the midpoint width
$\sigma/4$, and the first genuinely nonlinear effect is the term
$a\sigma^2(V')^2/128$, proportional to the square of the force and to
$a\sim1/\hbar$.

%% REV: new example. A quadratic potential supported on Z_3.
\begin{example}[A quadratic potential supported on $\Z_3$]\label{ex:trunc}
Let $p=3$, let $V(z)=z^2$ on $\Z_3$ and $V=0$ outside $\Z_3$, and let $x=0$,
$y=3$, so that $\ell=1$, $\rho=1$ and the contributing midpoints are
$z_q=\frac12,\frac32,\frac52$. By \cite[Example~A.2]{HK2},
$W^*[V](0,3)=\frac{35}4$. For the fermionic kernel, Corollary~\ref{cor:nuc}
gives $V_{\muf}(z)=z^2+\frac\sigma4z+\frac{a\sigma^2}{32}z^2+R_3(z)$, and
summing over the three midpoints,
$$
W^*[V_{\muf}](0,3)=\frac{35}{4}+\frac{9\sigma}{8}+\frac{35\,a\sigma^2}{128}+R,
\qquad\lvert R\rvert_3\le\lvert\sigma\rvert_3^3 .
$$
For $0<\lvert\sigma\rvert_3\le3^{-2}$ the term linear in $\sigma$ dominates,
and
$$
\big\lvert W^*[V_{\muf}](0,3)-W^*[V](0,3)\big\rvert_3
=3^{-2}\,\lvert\sigma\rvert_3,\qquad
\Big\lvert\frac{U^\infty_{\muf,\sigma}[V](3,0)}{U^\infty_{\delta_0}[V](3,0)}-1
\Big\rvert_3=3^{-2}\,\lvert a\sigma\rvert_3 .
$$
Thus the fermionic kernel, which leaves every amplitude of Mehler type
unchanged (Corollary~\ref{cor:loc}), renormalizes a quadratic potential
supported on $\Z_3$ already at first order in $\sigma$. The two statements
concern different models. In Section~\ref{sec:quad} the action is quadratic
on all of $\Qp$ and the kernels are centred at the stationary points of that
action, so that each mode enters through $\eta_r^2$ alone. Here the centres
are those of the free action, the potential is seen at $p^\ell$ midpoints
only, and the expansion
$V(z-\frac\sigma4\eta)=z^2-\frac\sigma2z\eta+\frac{\sigma^2}{16}\eta^2$
contains the term linear in $\eta$, which is integrated to
$m_1(\muf)=-\frac12$. Whether the fluctuations are visible is decided by the
support of the interaction and by the action whose stationary points carry
the kernels.
\end{example}

\begin{remark}[Flow equation]\label{rem:heat}
For $\nu\in\K$ the kernels $\nu^{*\alpha}$, $\alpha\in\Zp$, form a
one-parameter group (Lemma~\ref{lem:group}(2)), and
$V(\alpha):=D_{\nu^{*\alpha},\sigma}V$ is a flow on $\mathcal B_a$ with
$p$-adic flow parameter,
$V(\alpha+\alpha')=D_{\nu^{*\alpha},\sigma}V(\alpha')$. The cumulants
$\kappa_1=m_1$ and $\kappa_2=m_2-m_1^2$ are additive under convolution, so
that $m_1(\nu^{*\alpha})=\alpha\kappa_1$ and
$m_2(\nu^{*\alpha})=\alpha\kappa_2+\alpha^2\kappa_1^2$, and \eqref{eq:Vexp}
gives, modulo terms of order $\sigma^3$,
$$
\frac{\partial V}{\partial\alpha}=-\frac{\sigma\kappa_1}{4}\,V'
+\frac{\sigma^2\kappa_2}{32}\,\Big[V''-a\,(V')^2\Big].
$$
The bracket is the right-hand side of the Polchinski equation for the local
potential \cite{Polchinski}, with $a$ in the place of $1/\hbar$; it is
linearized by the Cole--Hopf substitution $F=e_p(-aV)$, which is the passage
from $V$ to the Boltzmann weight in \eqref{eq:dress}. The drift term reflects
the non-zero mean of the kernel. For the fair coin $b_{1/2}$ the diffusion
constant is $\kappa_2=\frac14$; for its inverse $\muf$ it is
$\kappa_2=-\frac14$. The fermionic kernel therefore generates the flow that
undoes one step of coarse graining by a fair coin. Over $\R$ such a backward
flow is ill posed; here it is an isometry of $\mathcal B_a$.
\end{remark}

%% REV: the orbit statement is made for a given bare potential.
\begin{remark}[Schemes]\label{rem:scheme}
By Theorem~\ref{thm:rigid} the continuum amplitudes obtained from all kernels
and widths, for all potentials in $\mathcal B_a$, are the amplitudes
$U_{\free}\,e_p(-aW^*[\,\cdot\,])$ of \cite{HK2}, and the group $\K$ permutes
them isometrically. For a given bare potential $V$ the continuum amplitudes
of all kernels are the amplitudes of the potentials in the orbit
$\{D_{\nu,\sigma}V:\nu\in\K\}$. A kernel is thus a renormalization scheme, and
$D_{\nu',\sigma}D_{\nu,\sigma}^{-1}$ is the finite renormalization that
relates two schemes; the group law
$D_{\nu,\sigma}D_{\nu',\sigma}=D_{\nu*\nu',\sigma}$ is the composition
property of Stueckelberg and Petermann \cite{StPet}. The scheme-independent
content is the perfect action $W^*$ itself, and its behaviour near coincident
points is governed by the Volkenborn integral of the renormalized potential
(Corollary~\ref{cor:volk}). Over $\R$ the analogous freedom is the choice of
the point of each slice at which the potential is evaluated, which leads to
the ordering terms of the time-sliced path integral
\cite{Schulman,Kleinert}.
\end{remark}

%% REV: new subsection and proposition.
\subsection{Scale covariance}

The renormalized potential $V_\nu$ does not depend on the level $N$ of the
time segment. The scale covariance of the perfect action of \cite{HK2}
therefore passes to the amplitudes with fluctuations. We write
$U^{\infty,N}_{\nu,\sigma}[V]$ when the level is to be displayed.

\begin{proposition}[Multiplicativity along the chain]\label{prop:chain}
Let $N\ge1$ and assume \eqref{eq:dom}. Let $x\ne y$ in $\Zp$ with
$\abs{y-x}\le p^{-1}$, and put $z_j=x+\frac jp(y-x)$ for $0\le j\le p$. Then
$$
U^{\infty,N}_{\nu,\sigma}[V](y,x)
=\prod_{j=0}^{p-1}U^{\infty,N-1}_{\nu,\sigma}[V](z_{j+1},z_j).
$$
\end{proposition}

\begin{proof}
The points $z_j$ lie in $\Zp$ and are distinct, and \eqref{eq:dom} holds at
level $N-1$. For the free part,
$\sum_{j}m(z_{j+1}-z_j)^2/(2p^{N-1})=m(y-x)^2/(2p^N)$. For the interaction,
$W^*[V_\nu](x,y)=\sum_{j=0}^{p-1}W^*[V_\nu](z_j,z_{j+1})$ by
\cite[Proposition~4.7(4)]{HK2}: with $\ell=v_p(y-x)$ the midpoints of the pair
$(z_j,z_{j+1})$ are $x+\rho\,(jp^{\ell-1}+q+\frac12)$, $0\le q<p^{\ell-1}$, and
together they are the $p^\ell$ midpoints of $(x,y)$. All terms, multiplied by
$a$, lie in $\Ep$, and the claim follows from \eqref{eq:limit} and the
additivity of $e_p$.
\end{proof}

The amplitude over a segment of level $N$ is thus the product of the
amplitudes over its $p$ subsegments of level $N-1$, taken along the
classical chain between the endpoints, in agreement with
\cite[Remark~4.11]{HK2} for $\nu=\delta_0$. It is the form in which the
semigroup property of the propagator appears in the present theory: the
intermediate positions are the nodes of the classical chain, and the
fluctuations around them have already been absorbed into $V_\nu$.

\section{Coincident points and the uniform force field}\label{sec:diag}

Theorem~\ref{thm:offdiag} gives the continuum amplitude for $x\ne y$, where
exactly $p^\ell=\abs{y-x}^{-1}$ slices feel the potential. As $y\to x$ this
number grows, and at $x=y$ all $p^M$ slices contribute. This section shows
that the continuum amplitude extends continuously to coincident points with
value $1$, that near coincident points it is governed by a Volkenborn
integral uniformly in the kernel, and that for a uniform force field the
refinement limit exists at coincident points as well. The mechanism is the
following estimate for sums of an analytic function over $p^L$ consecutive
integers.

\begin{lemma}\label{lem:powersum}
For $h\in\T$ and $L\ge0$,
$$
\Big\lvert\sum_{q=0}^{p^L-1}h(q)\Big\rvert_p\le p^{1-L}\norm h .
$$
\end{lemma}

%% REV: the relation to [HK2] is recorded.
\begin{proof}
Since $z^i=\sum_kS(i,k)\,k!\binom zk$ with Stirling numbers
$S(i,k)\in\Z$, the Mahler coefficients $a_k$ of $h$ satisfy
$\abs{a_k}\le\abs{k!}\norm h$. Now
$\sum_{q<p^L}\binom qk=\binom{p^L}{k+1}
=\frac{p^L}{k+1}\binom{p^L-1}{k}$, and $v_p(k!)\ge v_p(k+1)-1$: if
$k+1=p^s$ then $p^{s-1}\mid k!$ because $p^{s-1}\le k$, and otherwise
$p^s\le k$ for $p^s\,\Vert\,k+1$, so again $p^{s-1}\mid k!$. Hence each
term $a_k\binom{p^L}{k+1}$ has norm at most $p^{1-L}\norm h$.
\end{proof}

For $L\ge1$ the lemma is \cite[Corollary~4.5]{HK2} with $\alpha=0$ and
$\delta=1$, where it is derived from the Clausen--von Staudt theorem; the
proof above uses the Mahler expansion instead.

\begin{proposition}\label{prop:diag}
Assume \eqref{eq:dom}. For $x\ne y$ in $\Zp$ with $\ell=v_p(y-x)$,
$$
\begin{aligned}
\big\lvert W^*[V_\nu](x,y)\big\rvert_p&\le p^{1-\ell}\norm V,\\
\big\lvert U^\infty_{\nu,\sigma}[V](y,x)-1\big\rvert_p&\le
\max\big\{\abs{am}\,p^{N-2\ell},\ \abs a\norm V\,p^{1-\ell}\big\}.
\end{aligned}
$$
Consequently $U^\infty_{\nu,\sigma}[V]$ extends to a continuous function on
$\Zp\times\Zp$ with value $1$ at coincident points.
\end{proposition}

\begin{proof}
$W^*[V_\nu](x,y)=\sum_{q<p^\ell}h(q)$ with
$h(z)=V_\nu(x+\frac\rho2+\rho z)\in\T$ and $\norm h=\norm{V_\nu}=\norm V$,
because $z\mapsto x+\frac\rho2+\rho z$ is an isometry of $\T$; apply
Lemma~\ref{lem:powersum}. This is \cite[Theorem~4.9(2)]{HK2} for the
potential $V_\nu$. The second bound follows from
\eqref{eq:limit}, \eqref{eq:isom} and
$\abs{am(y-x)^2/(2p^N)}=\abs{am}p^{N-2\ell}$. Off the diagonal the function is
continuous by \cite[Theorem~4.9(2)]{HK2}, and the second bound gives the
continuity at the diagonal.
\end{proof}

The normalization $U^\infty(x,x)=1$ is the counterpart of the initial
condition of the real propagator; here it is reached as $y\to x$ at fixed
$N$, since the interaction is suppressed by the factor $p^{1-\ell}$ of the
power sums.

%% REV: new corollary. Volkenborn form, uniform in the kernel.
The leading behaviour near coincident points is given by the Volkenborn
integral $\int_{\Zp}f\,\dd\mu_{\Vol}:=\lim_{L\to\infty}p^{-L}\sum_{q<p^L}f(q)$
\cite{Volkenborn,Schikhof}, for which
$\int_{\Zp}z^k\,\dd\mu_{\Vol}=B_k$ is the $k$-th Bernoulli number.

\begin{corollary}[Volkenborn form, uniformly in the kernel]\label{cor:volk}
Assume \eqref{eq:dom}. Let $x\ne y$ in $\Zp$ with $\ell=v_p(y-x)\ge1$ and
$\rho=p^{-\ell}(y-x)$, and put
$$
\mathcal V_\nu(x,\rho):=\int_{\Zp}V_\nu\big(x+\tfrac\rho2+\rho z\big)\,
\dd\mu_{\Vol}(z).
$$
Then, for every $\nu\in\K$ and $\sigma\in\Zp$,
$$
\begin{aligned}
\big\lvert W^*[V_\nu](x,y)-p^\ell\,\mathcal V_\nu(x,\rho)\big\rvert_p
&\le p^{1-2\ell}\norm V,\\
\Big\lvert U^\infty_{\nu,\sigma}[V](y,x)-U_{\free}(y,x)\,
e_p\big(-a\,p^\ell\,\mathcal V_\nu(x,\rho)\big)\Big\rvert_p
&\le\abs a\,p^{1-2\ell}\norm V .
\end{aligned}
$$
\end{corollary}

\begin{proof}
The first estimate is \cite[Proposition~4.13]{HK2} for the potential $V_\nu$,
with $\norm{V_\nu}=\norm V$ by Theorem~\ref{thm:rigid}. Since
$\abs{\mathcal V_\nu(x,\rho)}\le p\norm V$ and $\ell\ge1$, the argument
$a\,p^\ell\,\mathcal V_\nu$ lies in $\Ep$, and the second estimate follows
from \eqref{eq:limit} and \eqref{eq:isom}.
\end{proof}

The two $p$-adic integrals of the theory thus act at two separate stages of
the same amplitude. The fluctuation integral against the kernel acts
locally, on the Boltzmann weight at each midpoint, and produces $V_\nu$; for
the fermionic kernel its moments are Euler numbers. The Volkenborn integral
averages $V_\nu$ over the $p^\ell=\abs{y-x}^{-1}$ midpoints that feel the
potential, and its moments are Bernoulli numbers. The error bound does not
depend on the kernel or on the width.

For a uniform force field the limit can be computed at coincident points as
well. Let $L_\nu(t):=\int_{\Zp}e_p(t\eta)\,\dd\nu(\eta)$, $t\in\Ep$, denote
the Laplace transform of the kernel. For the Bernoulli family and for the
fermionic kernel it equals
\[
L_{\nu_c}(t)=(1-c+c\,e_p(t))^{-1},
\qquad
L_{\muf}(t)=2/(1+e_p(t)).
\]

\begin{theorem}\label{thm:affine}
Let $V(z)=v_0+fz$ on $\Zp$ and assume \eqref{eq:dom}. Then, for all
$x,y\in\Zp$, the amplitude $U^{(M)}_{\nu,\sigma}[V](y,x)$ converges as
$M\to\infty$.
\begin{enumerate}
\item For $x\ne y$, with $\ell=v_p(y-x)$,
$$
U^\infty_{\nu,\sigma}[V](y,x)=e_p\Big(\frac{am(y-x)^2}{2p^N}\Big)\,
\Big[e_p\Big(-aV\Big(\frac{x+y}{2}\Big)\Big)\,
L_\nu\Big(\frac{a\sigma f}{4}\Big)\Big]^{p^\ell}.
$$
\item For $x=y$ and all $M\ge0$,
$$
\big\lvert U^{(M)}_{\nu,\sigma}[V](x,x)-1\big\rvert_p\le p^{1-M}\,
\abs a\max\{\abs m\,p^N,\ \norm V\}.
$$
\end{enumerate}
The limit is the continuous function of Proposition~\ref{prop:diag}.
\end{theorem}

\begin{proof}
(1) By \eqref{eq:dress},
$F_\nu(z)=e_p(-aV(z))\,L_\nu(a\sigma f/4)$, and
$\sum_{q<p^\ell}V(z_q)=p^\ell(v_0+fx)+f\rho\,p^{2\ell}/2
=p^\ell\,V\big(\frac{x+y}2\big)$. The claim follows from
Theorem~\ref{thm:offdiag}.

(2) Let $y=x$ and $K=p^M$. Then $\xi_r=x$, the classical action vanishes,
and all midpoints lie in $\Zp$. By \eqref{eq:mid},
$\sum_{i=0}^{K-1}P_i=Kx+\frac\sigma2\sum_{j=1}^{K-1}j(j+1)\,\eta_j$, and by
\eqref{eq:action} the kinetic part of the action is
$\frac{\kappa\sigma^2}2\sum_jj(j+1)\eta_j^2$. Hence
$$
U^{(M)}_{\nu,\sigma}[V](x,x)=e_p\big(-a\,p^M\,V(x)\big)
\prod_{j=0}^{p^M-1}\Psi(j),
$$
where
$$
\Psi(z):=\int_{\Zp}e_p\Big(z(z+1)\Big[\frac{a\kappa\sigma^2}{2}\eta^2
-\frac{a\sigma f}{2}\eta\Big]\Big)\dd\nu(\eta).
$$
Put $\epsilon:=\abs a\max\{\abs mp^N,\norm V\}<\rp$. Both coefficients in the
bracket have norm at most $\epsilon$, so $\Psi\in\T$,
$\norm{\Psi-1}\le\epsilon$, and $\logp\Psi\in\T$ has norm at most
$\epsilon$. By Lemma~\ref{lem:powersum},
$\abs{\sum_{j<p^M}\logp\Psi(j)}\le p^{1-M}\epsilon$, and
$\abs{a\,p^MV(x)}\le p^{-M}\epsilon$.
\end{proof}

%% REV: the last sentence refers to the arithmetic of p^M.
In a uniform force field the fluctuations contribute the factor
$L_\nu(a\sigma f/4)^{p^\ell}$, with $p^\ell=\abs{y-x}^{-1}$: the generating
function of the kernel evaluated at the force. For the fermionic kernel this
is a power of the Fermi--Dirac factor $2/(1+e_p(a\sigma f/4))$. Equivalently
the potential is shifted by the constant
$a^{-1}\logp\frac12\big(1+e_p(a\sigma f/4)\big)
=\frac{\sigma f}{8}+\frac{a\sigma^2f^2}{128}+\cdots$, in agreement with
Corollary~\ref{cor:nuc}. At coincident points all $p^M$ slices contribute to
the interaction, and the amplitude tends to $1$ by the arithmetic that
underlies Theorem~\ref{thm:lln}: the sum of an analytic function over $p^M$
consecutive integers tends to zero with $p^M$.

\section{Discussion}\label{sec:disc}

\subsection{The fluctuation factor over $\Qp$}

%% REV: this subsection. The statements on caustics, on the prefactor and on
%% the continuum limit are given in the form in which they are proved.
Each element of the Van Vleck--Morette formula \eqref{eq:VVM} has found its
form in the $\Cp$-valued theory. The character of the classical action is the
propagator of \cite{HK1}, with the renormalization theory of \cite{HK2}. The
conditional stationary points of the Gel'fand--Yaglom recursion are the
centres of the measures, and its solution $s_r$ gives the widths. The
Gaussian integral over each mode is replaced by the integral against a
fluctuation kernel; for the fermionic kernel it equals $1$, by the reflection
principle \textup{(R$0$)}, and the semiclassical approximation is exact for
quadratic actions of Mehler type at every partition level. The Maslov signs
are the weights of the alternating lattice whose completion is $\muf$. The
caustics themselves are absent for every kernel, since $\sinp$ has no zero in
its disc of convergence. The normalization constant attached to each slice
appears in nodal coordinates as the vacuum factor $\lambda_*$, and it
disappears from the continuum limit without subtraction. The
position-independent prefactor is, up to a correction of size
$\abs\beta^K$, the $p$-adic analytic function $\mathcal Z$ of the number $K$
of slices. Finally, the freedom in the discretization of the interaction is
the action $V\mapsto V_\nu$ of the group of kernels.

Behind all of these statements is one arithmetic fact, already at the origin
of the inversion of ultraviolet and infrared in \cite{HK2}: the number of
slices $p^M$ tends to zero in $\Zp$. Over $\R$, refinement accumulates
fluctuations, and the central limit theorem turns them into Wiener measure.
Over $\Qp$, refinement averages them out: by the law of large numbers of
Theorem~\ref{thm:lln} the path returns to the classical chain at the nodes of
every coarse partition (Corollary~\ref{cor:coarse}), extensive quantities
vanish, and the correlated part of the midpoints disappears
(Theorem~\ref{thm:offdiag}). The tree-level theory of \cite{HK1,HK2} is
therefore the universal continuum limit of the theories with fluctuations,
for the free particle and for analytic potentials supported on $\Zp$, and the
dependence on the kernel is carried entirely by the renormalized potential.

\subsection{The role of the fermionic kernel}

The fermionic measure enters the theory at three levels. Kinematically it is
the solution of the twisted invariance equation $(\tau+1)\nu=2\delta_0$, the
bounded measure closest to a Haar measure, and its generating function is the
Fermi--Dirac factor. Dynamically it is the non-atomic kernel of the Bernoulli
family for which the fluctuations leave every amplitude of Mehler type
unchanged, so that the propagators of the free particle and of the harmonic
oscillator obtained in \cite{HK1,HK2} are the full quantum amplitudes of the
theory with fermionic fluctuations. At the level of interactions it is the
inverse of a fair coin: the renormalized Boltzmann weight is the alternating
lattice sum of the bare one, and the bare weight is the two-point average of
the renormalized one. The paths themselves fluctuate non-trivially, with a
binomial limit law at each node (Corollary~\ref{cor:binomial}), so that the
theory possesses a genuine fluctuation layer whose net effect on quadratic
amplitudes vanishes identically. The three theories of this paper are
distinguished precisely by this layer. In the atomic theory of
\cite{HK1,HK2} there is no prefactor because the action is evaluated on one
configuration. In the conditional scheme with the fermionic kernel there is
no prefactor although the path fluctuates, because every mode integrates to
$1$. In the nodal scheme the modes are coupled, and the prefactor
$\mathcal Z$ appears.

\subsection{Renormalization-group structure}

%% REV: the two steps, fluctuation and decimation, are distinguished.
Combined with \cite{HK2}, Theorems~\ref{thm:offdiag} and~\ref{thm:rigid}
give the continuum amplitude the structure of a renormalization-group
trajectory with a single fluctuation step,
$$
V\ \longmapsto\ V_\nu=D_{\nu,\sigma}V\ \longmapsto\ W^*[V_\nu].
$$
In hierarchical models \cite{Dyson,BS,Meurice}, and in their $p$-adic
formulation \cite{LM,ACG}, each scale contributes one fluctuation integral
followed by a rescaling. Here the fluctuation integrals of all scales but one
are removed by refinement: the amplitude is obtained by applying
$\Theta^{\sigma/4}_\nu$ once to the Boltzmann weight and then performing the
pure decimation of \cite{HK2}, which sums the renormalized potential over the
$p^\ell=\abs{y-x}^{-1}$ midpoints of the equally spaced chain. The two steps
have different characters. The fluctuation step acts on local potentials at a
fixed scale; it is invertible and isometric, and the kernels act through it
as a group of scheme changes. The decimation step changes the scale and
produces the scale-covariant two-point action, with the spectrum $p^{2-b}$
of \cite[Section~6]{HK2}. Since $V_\nu$ does not depend on the level $N$, the
two steps commute with the change of scale, which is the content of
Proposition~\ref{prop:chain}. In this sense the perfect actions of \cite{HK2}
are stable under fluctuations, and $\K\cong1+T\OO[[T]]$ is the group of
fluctuation steps of the $\Cp$-valued path integral.

\subsection{Further directions}

%% REV: ``Composition law'' starts from Proposition 7.8; ``Coincident
%% points'' is new; ``Arithmetic of the prefactor'' uses the asymptotic form.
\emph{Composition law.} Proposition~\ref{prop:chain} composes the amplitudes
\eqref{eq:limit} of level $N-1$ along the classical chain into the amplitude
of level $N$. The natural next question is the composition in which the
intermediate position is integrated against a kernel, in the sense of the
evolution equation \cite[Eq.~(7)]{HK1}. The amplitudes depend on the time
segment through its level $N$, so that such a law relates consecutive levels;
the fermionic integral and the Volkenborn form of $W^*$ near coincident
points (Corollary~\ref{cor:volk}) suggest that it is governed by $p$-adic
Euler and Bernoulli numbers.

\emph{Coincident points.} For a uniform force field the refinement limit
exists at coincident points and agrees with the continuous extension of the
off-diagonal limit (Theorem~\ref{thm:affine}). For a general analytic
potential the same statement, with the rate $p^{1-M}$, is the natural
conjecture; at $x=y$ all $p^M$ midpoints contribute and remain correlated,
and the proof requires an extension of Lemma~\ref{lem:powersum} to sums of
dependent terms.

\emph{Spectral data.} By Corollary~\ref{cor:loc} the oscillator amplitude is
the character of the Mehler action of angle $K\theta$ for every $K$. Its
expansion in the variable $e_p(i\theta)$, when $i\in\Cp$ and the parameters
permit, and the relation of the resulting spectral data to the $p$-adic
spectral zeta functions of \cite{HKspec}, deserve a separate study.

\emph{Anharmonic actions.} For a general potential the centres may be placed
at the stationary nodes of the full block action, as in the variational
decimation of \cite[Section~3]{HK2}. The polymer expansion of
Theorem~\ref{thm:polymer} then becomes a loop expansion in powers of $1/a$
with Euler numbers as vertex weights. Example~\ref{ex:trunc} shows that the
choice of the centres matters already for quadratic potentials.

\emph{Correlated kernels and fields.} We have used product kernels. Kernels
on $\Zp^{K-1}$ that are not products, and in particular projective families
indexed by the partition level, lead to path measures; the group structure
and Theorem~\ref{thm:lln} extend to several variables through the
multivariable Amice transform. The extension to several degrees of freedom
and to lattice fields with values in $\Cp$ would give a $\Cp$-valued
counterpart of the hierarchical models.

\emph{Arithmetic of the prefactor.} The coefficients of the polymer series
$\Delta(u)$ are polynomials in Euler numbers, and the analytic function
$\mathcal Z(k)$ is determined by the sequence $Z^{(K)}$
(Theorem~\ref{thm:spectral}). A closed form for
$\lambda_*(\beta,C)$ and its relation to the $p$-adic Euler zeta functions of
\cite{KH12}, which already govern the lattice moments of
Section~\ref{sec:lattice}, are of independent number-theoretic interest.

\end{document}